\documentclass[11pt]{article}

\usepackage[numbers]{natbib}
\usepackage{amsmath,amssymb,amsthm}
\numberwithin{equation}{section}
\usepackage{geometry}
\usepackage{enumitem}
\usepackage{hyperref}
\usepackage{amsthm}
\usepackage{booktabs}
\usepackage{tabularx}
\usepackage{array}
\usepackage{comment}

\newtheorem{theorem}{Theorem}[section]
\newtheorem{lemma}[theorem]{Lemma}
\newtheorem{corollary}[theorem]{Corollary}

\newcommand{\R}{\mathbb{R}}
\newcommand{\dd}{\mathrm{d}}
\newcommand{\T}{\mathsf{T}}
\newcommand{\cA}{\mathcal{A}}
\newcommand{\cG}{\mathcal{G}}
\newcommand{\cS}{\mathcal{S}}
\title{From Stationary Action to Least Constraint:
A Unified Residual Variational Framework for Classical Mechanics}

\author{%
Aishani Das-Ghosh$^{1}$,
Neelesh A. Patankar$^{2,1,*}$\\[1em]
$^{1}$Department of Engineering Sciences and Applied Mathematics,\\
Northwestern University, Evanston, IL 60208, USA\\[0.5em]
$^{2}$Department of Mechanical Engineering,\\
Northwestern University, Evanston, IL 60208, USA\\[0.5em]
$^{*}$Corresponding author:
\href{mailto:n-patankar@northwestern.edu}{n-patankar@northwestern.edu}
}

\date{}

\begin{document}

\maketitle

\begin{abstract}

Hamilton's principle of stationary action and Gauss' principle of least constraint provide distinct variational descriptions of classical mechanics: one determines trajectories through a time-integrated stationary action, while the other determines constrained accelerations through instantaneous minimization. We establish a rigorous bridge between these perspectives using a common mass-weighted force-balance residual for smooth holonomically constrained mechanical systems, including velocity-dependent dissipative forces. At fixed configuration and velocity, minimizing the quadratic residual over admissible accelerations and constraint reaction multipliers uniquely recovers the physical constrained dynamics for any positive-definite residual weight. With inverse-mass weighting, eliminating the reaction multipliers yields the classical Gauss objective up to an acceleration-independent constant. Integrating the same residual density over time instead gives a higher-order variational action whose stationary equations contain the original second-order dynamics as a zero-residual branch. We prove that suitable same-endpoint residual conditions eliminate nonphysical stationary branches, making global stationarity equivalent to the physical equations of motion. 
The formulation is consistent with generalized-coordinate and reference-frame transformations when the residual metric and forces transform appropriately. A rigid-rod pendulum with linear drag illustrates the constructions. Thus, instantaneous least constraint and trajectory-level stationary action are connected by a single residual framework, with their equivalence to physical mechanics governed by explicit variational and endpoint conditions.

\end{abstract}

\section{Introduction}

Variational principles provide one of the most powerful organizing frameworks in classical mechanics. Among them, Hamilton's principle of stationary action and Gauss' principle of least constraint occupy
foundational but conceptually distinct roles \citep{lanczos_variational_1986,papastavridis_analytical_2014}.
Hamilton's principle determines motion through stationarity of a time-integrated action over trajectories with prescribed endpoint data \citep{hamilton_general_1834,hamilton_second_1835}. Gauss' principle instead determines the acceleration instantaneously by minimizing its mass-weighted deviation from the impressed acceleration, subject to the acceleration-level constraints
\citep{gauss_new_1829,udwadia_explicit_2006, udwadia_analytical_2008,udwadia_equations_2010}. Thus, Hamilton's principle is a trajectory-level stationarity principle, whereas Gauss' principle is a fixed-time acceleration-level minimization principle. Within their respective domains, these principles recover the classical equations of constrained motion through different variational problems. Hamilton's conventional action is constructed from the first-order mechanical Lagrangian $T-V$ ($T$ and $V$ are kinetic and potential energies, respectively), while Gauss' objective is a positive quadratic function of the acceleration. 

The treatment of nonconservative forces highlights the distinction between
Hamilton's and Gauss' principles and motivates the alternative
stationary-action formulation developed here. Gauss' principle accommodates
velocity-dependent dissipation as an impressed force because the configuration
and velocity are held fixed as the acceleration varies. This instantaneous minimization can be interpreted as a projection of the unconstrained
acceleration onto the set of admissible accelerations
\citep{gonzalez_variational_2021, duraisamy_gauss_2026}. The conventional
Hamilton principle, however, does not directly provide a stationary action for
generic nonconservative dynamics. Rayleigh dissipation functions and forced
Euler--Lagrange equations are often effective, but the dissipative terms are
supplied separately from the action
\citep{goldstein_classical_2008,strutt_general_1871}.
 Alternative variational treatments of nonconservative dynamics include Galley's doubled-variable initial-value formulation and Herglotz-type formulations, in which the Lagrangian depends on an additional action variable and the resulting dynamics admit a contact-geometric interpretation \citep{galley_classical_2013,contact_herglotz_2022}. 

Residual-squared actions also belong to a broader family of least-squares variational formulations, including general constructions for nonlinear problems and their numerical analysis \citep{tonti_variational_1984,bochev_gunzburger_1998}. Higher-order residual actions for nonconservative mechanics have been considered previously \citep{sanders_intrinsic_2024,sanders_extension_2024}. Separately, Gauss-type principles involving higher derivatives of acceleration have been proposed for nonholonomic systems \citep{zhang_generalization_2025}. Our focus is different: an explicitly constrained, force-balance residual with reaction multipliers, the precise relation of its instantaneous minimum to the classical Gauss functional, and sufficient endpoint conditions under which the stationary equations of the integrated action recover the physical dynamics.

Following our prior preliminary study describing a mass-weighted residual action as a variational bridge between stationary action and Gauss' principle \citep{das2026stationary}, the present analysis establishes the precise conditions under which the instantaneous and time-integrated residual formulations recover the same constrained mechanics. To this end, one formulation we consider is the constrained force-balance residual
\begin{equation}
   \textbf{ R}(\boldsymbol{q}, \boldsymbol{\dot q}, \boldsymbol{\ddot q}, \boldsymbol{\lambda},t)
    =
    \textbf{M}(\boldsymbol{q}) \boldsymbol{\ddot q}-\textbf{b}(\boldsymbol{q},\boldsymbol{\dot q},t)-\textbf{J}(\boldsymbol{q})^{\mathsf T} \boldsymbol{\lambda}
\end{equation}
and the mass-weighted quadratic residual density
\begin{equation}
    L_R
    =
    \frac12\textbf{R}^{\mathsf T}\textbf{M}^{-1}\textbf{R}.
\end{equation}
Here, $\mathbf{M}(\boldsymbol{q})$ is the symmetric positive-definite
mass matrix that defines the kinetic-energy metric through
$T = \frac{1}{2}\dot{\boldsymbol{q}}^{T}
\mathbf{M}(\boldsymbol{q})\dot{\boldsymbol{q}}$
and appears as the coefficient of generalized acceleration
in the equations of motion. Its inverse,
$\mathbf{M}^{-1}(\boldsymbol{q})$, provides the corresponding
quadratic weighting of the generalized force residual $\mathbf{R}$.
At fixed $(\boldsymbol{q},\dot{\boldsymbol{q}},t)$,
minimization of the mass-weighted quadratic residual
over kinematically admissible accelerations and
constraint reaction multipliers yields a unique
zero-residual solution under suitable assumptions, as established
later in the manuscript. 

Integrating the same residual density over time produces a different variational problem. Stationarity of
\begin{equation}
    \mathcal S_R
    =
    \int_{t_1}^{t_2}L_R\,dt
\end{equation}
yields higher-order equations, which we refer to as the constrained normal equations, by analogy with the normal equations of least-squares minimization, where the residual is orthogonal to the admissible variations of the model response. Every admissible physical trajectory satisfying $\textbf{R}=0$ is equivalent to the equations of motion and is stationary for this action.
Whether $\textbf{R}=0$ for the converse problem depends on the boundary
conditions, among other factors.

The paper is organized as follows. Section~2 formulates instantaneous residual minimization and the time-integrated stationary action. Section~3 proves that same-endpoint residual Cauchy data eliminate nonphysical stationary branches. Section~4 distinguishes physical initial-value problems from two-point variational boundary-value problems; Section~5 examines alternative endpoint conditions. Section~6 presents the conclusion. Appendix~\ref{app:gauss-p} establishes the relation to classical Gauss minimization, Appendix~\ref{app:boundary_conditions} analyzes boundary conditions and residual uniqueness, Appendix~\ref{app:invariance} treats coordinate and reference-frame transformations, and Appendix~\ref{app:pendulum} develops the rigid-rod pendulum with linear drag.

\section{Residual Formulation and Mass-Weighted Quadratic Functional}

In the following overview of the higher-order mass-weighted functional, we consider a physical system in any number of dimensions, in generalized coordinates subject to smooth, time-independent (scleronomic), ideal holonomic constraints $\mathbf g(\boldsymbol q)=\mathbf0$; the reaction forces are represented by $\mathbf J^{\T}\boldsymbol\lambda$. The results below do not assert equivalence for rheonomic or nonholonomic constraints.  
Throughout this work, all trajectories, multipliers, and variations are
assumed to be classical functions (i.e. possessing sufficient differentiability for the equations to hold in the pointwise sense) on the closed interval
\([t_1,t_2]\). 

Let $\boldsymbol{q}:[t_1,t_2]\to\R^n$ denote the generalized coordinates and let
$\boldsymbol{\lambda}:[t_1,t_2]\to\R^m$ denote the multipliers associated with the
smooth holonomic constraints
\begin{equation}
  \textbf{g}(\boldsymbol{q})=\textbf{0},
  \qquad
  \textbf{J}(\boldsymbol{q}):=\nabla\textbf{g}(\boldsymbol{q})\in\R^{m\times n}.
  \label{eq:constraint}
\end{equation}
The force-balance residual is assumed to be affine in the acceleration $\boldsymbol{\ddot q}$ and
the Lagrange multiplier $\boldsymbol{\lambda}$:
\begin{equation}
  \textbf{R}(\boldsymbol{q},\boldsymbol{\dot q},\boldsymbol{\ddot q},\boldsymbol{\lambda},t)
  =\textbf{M}(\boldsymbol{q})\boldsymbol{\ddot q}-\textbf{b}(\boldsymbol{q},\boldsymbol{\dot q},t)-\textbf{J}(\boldsymbol{q})^{\T}\boldsymbol{\lambda}, 
  \label{eq:residual}
\end{equation}
where $\mathbf M$ is the mass matrix and $\mathbf b$ collects the applied generalized forces and the velocity-dependent terms moved to the right-hand side of the mechanical equations. 
In what follows, we formulate and prove several variational problems that arise from the higher order variational action. In section \ref{sec:instant-min}, we state the form of the unique stationary solution that satisfies the physical constraints at each instant in time. In section \ref{sec:global-stationarity}, we state the stationary higher order equations of motion that arise from taking the variation of the integrated residual action with befitting boundary conditions. In Section~\ref{sec: rel-form}, we establish that
instantaneous residual minimization along an admissible
trajectory implies stationarity of the time-integrated
residual action.

\subsection{Instantaneous minimization} \label{sec:instant-min} 

Consider the physical system at a given time $t$. At a fixed state \((\boldsymbol{q},\dot{\boldsymbol{q}},t)\) consistent with the holonomic constraints and their velocity-level consequences satisfying
\begin{equation}
 \textbf{ g}(\boldsymbol{q})=\textbf{0},
  \qquad
  \textbf{J}(\boldsymbol{q})\boldsymbol{\dot q}=\textbf{0},
  \label{eq:position-velocity-constraints}
\end{equation}
differentiate $\textbf{J}(\boldsymbol{q})\boldsymbol{\dot q}=\textbf{0}$ in time to obtain the acceleration constraint
\begin{equation}
  \textbf{J}(\boldsymbol{q})\textbf{a}+\textbf{c}(\boldsymbol{q},\boldsymbol{\dot q})=\textbf{0},
  \qquad
  \textbf{c}(\boldsymbol{q},\boldsymbol{\dot q}):=  \dot{\mathbf{J}}(\boldsymbol{q}) \dot{\boldsymbol{q}}.
  \label{eq:acceleration-constraint}
\end{equation}
Define the affine space of kinematically admissible accelerations by
\begin{equation}
  \cA(\boldsymbol{q},\boldsymbol{\dot q})
  :=\{\textbf{a}\in\R^n:\textbf{J}(\boldsymbol{q})\textbf{a}+\textbf{c}(\boldsymbol{q},\boldsymbol{\dot q})=\textbf{0}\}.
  \label{eq:admissible-accelerations}
\end{equation}
As before, the symmetric mass matrix is $\textbf{M}=\textbf{M}^{\T}\succ0$ (positive definite) and define the higher order Gaussian objective function
\begin{equation}
  \cG(\textbf{a},\boldsymbol{\lambda})
  :=L_R = \frac12 \textbf{R}^{\T}
     \textbf{W}\textbf{R} = \frac12(\mathbf M\mathbf a-\textbf{b}-\textbf{J}^{\T}\boldsymbol{\lambda})^{\T}
     \textbf{W}(\mathbf M\mathbf a-\textbf{b}-\textbf{J}^{\T}\boldsymbol{\lambda}),
  \label{eq:instantaneous-functional}
\end{equation}
where $\boldsymbol{q}$, $\boldsymbol{\dot q}$, and $t$ are held fixed. For a discussion on the equivalence of the higher order Gaussian objective function to the classical Gaussian objective function, we direct readers to Appendix \ref{app:gauss-p}.  
\begin{theorem}[Unique instantaneous residual minimizer]
\label{thm:instantaneous-minimum}
Assume that $\textbf{M}=\textbf{M}^{\T}\succ0$, $\textbf{W}=\textbf{W}^{\T}\succ0$, and $\textbf{J}$ has full row
rank.  Then the restriction of $\cG$ to
$\cA(\boldsymbol{q},\boldsymbol{\dot q})\times\R^m$ has a unique minimizer
$(\boldsymbol{a_*},\boldsymbol{\lambda}_*)$.  This pair is the unique solution of
\begin{equation}
  \textbf{M}\boldsymbol{a_*}-\textbf{b}-\textbf{J}^{\T}\boldsymbol{\lambda}_*=0,
  \qquad
  \textbf{J}\boldsymbol{a_*}+\textbf{c}=0.
  \label{eq:instantaneous-eom}
\end{equation}
Equivalently, on the admissible set,
\begin{equation}
  (\textbf{a}_*,\boldsymbol{\lambda}_*)\text{ minimizes }\cG
  \quad\Longleftrightarrow\quad
  \textbf{R}(\boldsymbol{q},\boldsymbol{\dot q},\textbf{a}_*,\boldsymbol{\lambda}_*,t)=0.
  \label{eq:minimizer-residual-equivalence}
\end{equation}
Thus, minimizing $\cG$ is equivalent to the equation of motion $\textbf{\textit{R}} = \mathbf{0}$.
\end{theorem}

\begin{proof}
We first prove that there exists exactly one admissible pair with zero
residual.  The two equations in \eqref{eq:instantaneous-eom} are equivalent
to the system
\begin{equation}
  \begin{bmatrix}
    \textbf{M}&-\textbf{J}^{\T}\\
    \textbf{J}&0
  \end{bmatrix}
  \begin{bmatrix}\boldsymbol{a_*}\\\boldsymbol{\lambda}_*\end{bmatrix}
  =
  \begin{bmatrix}\textbf{b}\\-\textbf{c}\end{bmatrix}.
  \label{eq:saddle-system}
\end{equation}
We can perform symbolic matrix multiplication to obtain expressions for the admissible acceleration $\textbf{a}_*$ and its corresponding constraint force $\boldsymbol{\lambda}_*$. Since $\textbf{M}$ is invertible, the first equation is
\[
 \boldsymbol{a_*}=\textbf{M}^{-1}(\textbf{b}+\textbf{J}^{\T}\boldsymbol{\lambda}_*).
\]
Substitution into the second equation, $\mathbf J\mathbf a_* = -\textbf{c}$, yields
\begin{equation}
  \textbf{J}\textbf{M}^{-1}\textbf{J}^{\T}\boldsymbol{\lambda}_*
  =-\textbf{c}-\textbf{J}\textbf{M}^{-1}\textbf{b}.
  \label{eq:schur-system}
\end{equation}
By the definition of positive definite matrices, for every nonzero $\textbf{y}\in\R^m$,
\[
  \textbf{y}^{\T}\textbf{J}\textbf{M}^{-1}\textbf{J}^{\T}\textbf{y}
  =(\textbf{J}^{\T}\textbf{y})^{\T}\textbf{M}^{-1}(\textbf{J}^{\T}\textbf{y})>0,
\]
because $\textbf{M}^{-1}\succ0$ (since $\textbf{M}\succ0$) and full row rank of $\textbf{J}$ makes $\textbf{J}^{\T}$
injective.  Hence $\textbf{J}\textbf{M}^{-1}\textbf{J}^{\T}$ is positive definite and therefore
invertible.  Equation \eqref{eq:schur-system} determines a unique
$\boldsymbol{\lambda}_*$, after which the first block row determines a unique $\boldsymbol{a_*}$.  The
resulting pair belongs to $\cA(\boldsymbol{q},\boldsymbol{\dot q})$ and satisfies $\textbf{R}=0$.
Because $\textbf{W}\succ0$, the functional \eqref{eq:instantaneous-functional}
satisfies $\cG(\boldsymbol{a},\boldsymbol{\lambda})\geq0$ for every admissible pair.  At the pair just
constructed, $\textbf{R}=\textbf{0}$ and therefore $\cG(\boldsymbol{a_*},\boldsymbol{\lambda}_*)=0$.  Thus
$(\boldsymbol{a_*},\boldsymbol{\lambda}_*)$ is a global minimizer.

Since it is known that strictly convex functions have unique global minimizers, for completeness, we prove strict convexity on the admissible set. A
perturbation $(\textbf{h},\boldsymbol{\mu})$ tangent to
$\cA(\boldsymbol{q},\boldsymbol{\dot q})\times\R^m$ satisfies $\textbf{J}\textbf{h}=\textbf{0}$.  Since $\cG$ is quadratic in
$(\textbf{a},\boldsymbol{\lambda})$ at fixed $(\boldsymbol{q},\boldsymbol{\dot q},t)$, its second variation in this direction
is
\begin{equation}
  \delta^2\cG[(\textbf{h},\boldsymbol{\mu})]
  =(\mathbf M\mathbf h-\textbf{J}^{\T}\boldsymbol{\mu})^{\T}\textbf{W}(\mathbf M\mathbf h-\textbf{J}^{\T}\boldsymbol{\mu}).
  \label{eq:instantaneous-second-variation}
\end{equation}
This quantity is nonnegative.  If it is zero, positive definiteness of $\textbf{W}$
implies
\[
  \mathbf M\mathbf h-\textbf{J}^{\T}\boldsymbol{\mu}=\textbf{0}.
\]
Thus $\textbf{h}=\textbf{M}^{-1}\textbf{J}^{\T}\boldsymbol{\mu}$.  Applying $\textbf{J}$ and using $\textbf{J}\textbf{h}=\textbf{0}$ gives
\[
  \textbf{J}\textbf{M}^{-1}\textbf{J}^{\T}\boldsymbol{\mu}=\textbf{0}.
\]
Because the matrix $\mathbf J\mathbf M^{-1}\mathbf J^{\T}$ is positive definite and hence invertible, $\boldsymbol\mu=\mathbf0$, and consequently
$\textbf{h}=\textbf{0}$.  Hence the second variation is positive for every nonzero admissible
perturbation.  The restriction of $\cG$ is therefore strictly convex.

Strict convexity shows directly that the global minimizer is unique, as long as it is applied at fixed $(\boldsymbol{q}, \dot{\boldsymbol{q}}, t)$ over admissible $(\textbf{a}, \boldsymbol{\lambda})$ and not entire trajectories. It also
proves \eqref{eq:minimizer-residual-equivalence}: the zero-residual pair is
the unique minimizer, while any admissible pair satisfying $\textbf{R}=\textbf{0}$ attains the
same minimum value zero and must therefore coincide with it.
\end{proof}

\subsection{Global stationarity} \label{sec:global-stationarity}

Let $\mathbf W(\mathbf q) = \mathbf W(\mathbf q)^T \succ 0$ be a smooth symmetric positive-definite weight matrix, for example the mechanical weight $\mathbf W = \mathbf M^{-1}$.
Construct action $\cS[\boldsymbol{q},\boldsymbol{\lambda},\boldsymbol{\zeta}]$ using the higher order Lagrangian $L_R$ in terms of the residual as
\begin{align}
  L_R(\boldsymbol{q},\dot{\boldsymbol{q}},
  \ddot{\boldsymbol{q}},\boldsymbol{\lambda},t)
  &=\frac12 \textbf{R}^{\T}\textbf{W}(\boldsymbol{q})\textbf{R},
  \label{eq:residual-lagrangian}\\
  \cS[\boldsymbol{q},\boldsymbol{\lambda},\boldsymbol{\zeta}]
  &=\int_{t_1}^{t_2}
    \left(\frac12\textbf{R}^{\T}\textbf{W}(\boldsymbol{q})\textbf{R}
    +\boldsymbol{\zeta}^{\T}\textbf{g}(\boldsymbol{q})\right)\dd t,
  \label{eq:residual-action}
\end{align}
where the action is augmented to account for the holonomic
constraint $\textbf{g}(\boldsymbol{q})=\boldsymbol{0}$.
We re-emphasize that the higher order Lagrangian $L_R$ has the same form
as the higher order Gaussian objective function $\cG$ in
\eqref{eq:instantaneous-functional}. Here, the new Lagrange
multiplier $\boldsymbol{\zeta}:[t_1,t_2]\to\R^m$ enforces the
holonomic constraint in the resulting higher-order equations
of motion.

We prescribe the initial position and velocity of the
physical system, together with homogeneous terminal
conditions on the residual and its time derivative:
\begin{equation}
\begin{aligned}
\boldsymbol{q}(t_1)&=\boldsymbol{q}_1,
&\dot{\boldsymbol{q}}(t_1)&=\boldsymbol{v}_1,\\
\textbf{R}(t_2)&=\textbf{0},
&\dot{\textbf{R}}(t_2)&=\textbf{0}.
\end{aligned}
\label{eq:endpoint-data}
\end{equation}
The initial data are assumed compatible with the holonomic
constraints. The two terminal residual conditions select
the zero-residual branch of the higher-order equations,
as established in Section~\ref{sec: adjoint}.

We use variations
\[
  \boldsymbol{\eta}=\delta \boldsymbol{q},
  \qquad
  \boldsymbol{\mu}=\delta\boldsymbol{\lambda},
  \qquad
  \boldsymbol{\nu}=\delta\boldsymbol{\zeta},
\]
with
\begin{equation}
\begin{aligned}
\boldsymbol{\eta}(t_1)
&=\dot{\boldsymbol{\eta}}(t_1)=\textbf{0},\\
\delta\textbf{R}(t_2)
&=\delta\dot{\textbf{R}}(t_2)=\textbf{0}.
\end{aligned}
\label{eq:endpoint-variations}
\end{equation}
Thus, variations preserve the prescribed initial state and
terminal residual data. The variations
$\boldsymbol{\eta}$ and $\boldsymbol{\mu}$ are coupled
at the terminal endpoint through the residual conditions,
but arbitrary compactly supported variations are permitted
in the interior. The variation $\boldsymbol{\nu}$ is arbitrary.
All functions are assumed sufficiently regular for the
following variations and integrations by parts.

\begin{theorem}[Constrained normal equations for the residual action]
\label{thm:global-stationarity}
A sufficiently regular triple
$(\boldsymbol{q},\boldsymbol{\lambda},\boldsymbol{\zeta})$
satisfying the endpoint conditions \eqref{eq:endpoint-data}
is stationary for the action \eqref{eq:residual-action}
under the variations \eqref{eq:endpoint-variations}
if and only if the following normal equations are satisfied:
\begin{subequations}
    \label{eq:normal-system}
\begin{align}
  \textbf{g}(\boldsymbol{q})&=\textbf{0},
  \label{eq:normal-g}\\
  \textbf{J}(\boldsymbol{q})\textbf{W}(\boldsymbol{q})\textbf{R}
  &=\textbf{0},
  \label{eq:normal-lambda}\\
  \bigg(\frac{\partial \textbf{R}}{\partial \boldsymbol{q}}\bigg)^{\T}
  \mathbf W\mathbf R
  &-\frac{d}{dt}
  \bigg[
  \bigg(\frac{\partial \textbf{R}}{\partial \dot{\boldsymbol{q}}}\bigg)^{\T}
  \mathbf W\mathbf R
  \bigg]\notag\\
  &+\frac{d^2}{dt^2}
  \bigg[
  \bigg(\frac{\partial \textbf{R}}{\partial \ddot{\boldsymbol{q}}}\bigg)^{\T}
  \mathbf W\mathbf R
  \bigg]\notag\\
  &+\frac12\textbf{R}^{\T}
  \bigg[\frac{\partial \textbf{W}}{\partial \boldsymbol{q}}\bigg]
  \textbf{R}
  +\textbf{J}^{\T}\boldsymbol{\zeta}
  =\textbf{0}.
  \label{eq: normal-q}
\end{align}
\end{subequations}
The additional implication that the above normal equations and the prescribed endpoint conditions implies
$\textbf{R}=\textbf{0}$ throughout the time interval, is
established in Theorem~\ref{thm:equivalence}.

Conversely, every sufficiently regular pair
$(\boldsymbol{q},\boldsymbol{\lambda})$ satisfying
$\textbf{g}(\boldsymbol{q})=\textbf{0}$,
$\textbf{R}=\textbf{0}$, and the prescribed initial data
makes $(\boldsymbol{q},\boldsymbol{\lambda},\textbf{0})$
stationary for $\cS$.

\end{theorem}

Note that $\partial\mathbf{W}/\partial\mathbf{q}$ denotes
the third-order tensor with components
$\partial W_{ij}/\partial q_k$. We use the contraction
convention
\[
\left[
\mathbf{R}^{T}
\frac{\partial\mathbf{W}}{\partial\mathbf{q}}
\mathbf{R}
\right]_k
:=
\sum_{i,j}
R_i\frac{\partial W_{ij}}{\partial q_k}R_j.
\]

\begin{proof}
The first variation of the higher order Lagrangian is
\begin{equation}
  \delta L_R
  =(\delta \textbf{R})^{\T}\mathbf W\mathbf R
  +\frac12\textbf{R}^{\T}(\delta \textbf{W})\textbf{R}.
  \label{eq:first-variation-LR}
\end{equation}
From \eqref{eq:residual},
\begin{equation}
  \delta \textbf{R}
  = \frac{\partial \textbf{R}}{\partial \boldsymbol{q}}
    \boldsymbol{\eta}
  + \frac{\partial \textbf{R}}{\partial \dot{\boldsymbol{q}}}
    \dot{\boldsymbol{\eta}}
  + \frac{\partial \textbf{R}}{\partial \ddot{\boldsymbol{q}}}
    \ddot{\boldsymbol{\eta}}
  - \textbf{J}^{\T}\boldsymbol{\mu}.
  \label{eq:residual-variation}
\end{equation}
The complete first variation of the action is therefore
\begin{align}
  \delta\cS
  =\int_{t_1}^{t_2}\Big[&
    \bigg(
    \frac{\partial \textbf{R}}{\partial \boldsymbol{q}}
      \boldsymbol{\eta}
    +\frac{\partial \textbf{R}}{\partial \dot{\boldsymbol{q}}}
      \dot{\boldsymbol{\eta}}
    +\frac{\partial \textbf{R}}{\partial \ddot{\boldsymbol{q}}}
      \ddot{\boldsymbol{\eta}}
    -\textbf{J}^{\T}\boldsymbol{\mu}
    \bigg)^{\T}\mathbf W\mathbf R
    \notag\\
    &+\frac12\boldsymbol{\eta}^{\T}
    \bigg(
    \textbf{R}^{\T}
    \bigg[\frac{\partial \textbf{W}}{\partial \boldsymbol{q}}\bigg]
    \textbf{R}
    \bigg)
    \notag\\
    &+\boldsymbol{\nu}^{\T}\textbf{g}(\boldsymbol{q})
    +\boldsymbol{\zeta}^{\T}\textbf{J}(\boldsymbol{q})
      \boldsymbol{\eta}
  \Big]\,dt.
  \label{eq:complete-first-variation}
\end{align}
Because $\boldsymbol{\nu}$ is arbitrary, stationarity
with respect to $\boldsymbol{\zeta}$ and the
fundamental lemma of the calculus of variations give
$\textbf{g}(\boldsymbol{q})=\textbf{0}$.
Similarly, the terms involving the arbitrary interior
variation $\boldsymbol{\mu}$ are
\begin{equation}
    -\int_{t_1}^{t_2}
    \boldsymbol{\mu}^{\T}\mathbf J\mathbf W\mathbf R\,dt=0.
\end{equation}
Thus, stationarity with respect to
$\boldsymbol{\lambda}$ gives
\begin{equation}
    \mathbf J\mathbf W\mathbf R=\textbf{0}.
\end{equation}
Equation~\eqref{eq:normal-lambda} states precisely that the weighted residual $\mathbf W\mathbf R$ belongs to $\ker\mathbf J$, the tangent space of admissible velocities; it does not imply that the unweighted residual $\mathbf R$ is tangent for an arbitrary positive-definite weight. For the rigid pendulum in Appendix~\ref{app:pendulum}, $\mathbf J=(1\;0)$ and the chosen inverse-mass weight is diagonal, so $R_r=0$, while the angular residual $R_\theta$ is determined by \eqref{eq: normal-q} and the temporal boundary conditions.

It remains to consider the variation in
$\boldsymbol{q}$. Integrating the term containing
$\dot{\boldsymbol{\eta}}$ once and the term containing
$\ddot{\boldsymbol{\eta}}$ twice yields
\begin{align}
&\int_{t_1}^{t_2}
\dot{\boldsymbol{\eta}}^{\T}
\bigg(\frac{\partial\textbf{R}}
{\partial\dot{\boldsymbol{q}}}\bigg)^{\T}
\mathbf W\mathbf R\,dt
\notag\\
&=
\bigg[
\boldsymbol{\eta}^{\T}
\bigg(\frac{\partial\textbf{R}}
{\partial\dot{\boldsymbol{q}}}\bigg)^{\T}
\mathbf W\mathbf R
\bigg]_{t_1}^{t_2}
\notag\\
&\quad-
\int_{t_1}^{t_2}
\boldsymbol{\eta}^{\T}
\frac{d}{dt}
\bigg[
\bigg(\frac{\partial\textbf{R}}
{\partial\dot{\boldsymbol{q}}}\bigg)^{\T}
\mathbf W\mathbf R
\bigg]\,dt,
\end{align}
and
\begin{align}
&\int_{t_1}^{t_2}
\ddot{\boldsymbol{\eta}}^{\T}
\bigg(\frac{\partial\textbf{R}}
{\partial\ddot{\boldsymbol{q}}}\bigg)^{\T}
\mathbf W\mathbf R\,dt
\notag\\
&=
\bigg[
\dot{\boldsymbol{\eta}}^{\T}
\bigg(\frac{\partial\textbf{R}}
{\partial\ddot{\boldsymbol{q}}}\bigg)^{\T}
\mathbf W\mathbf R
-
\boldsymbol{\eta}^{\T}
\frac{d}{dt}
\bigg(
\bigg(\frac{\partial\textbf{R}}
{\partial\ddot{\boldsymbol{q}}}\bigg)^{\T}
\mathbf W\mathbf R
\bigg)
\bigg]_{t_1}^{t_2}
\notag\\
&\quad+
\int_{t_1}^{t_2}
\boldsymbol{\eta}^{\T}
\frac{d^2}{dt^2}
\bigg[
\bigg(\frac{\partial\textbf{R}}
{\partial\ddot{\boldsymbol{q}}}\bigg)^{\T}
\mathbf W\mathbf R
\bigg]\,dt.
\end{align}
We now show that the boundary terms vanish under
\eqref{eq:endpoint-data}--\eqref{eq:endpoint-variations}.
At $t_1$, both $\boldsymbol{\eta}$ and
$\dot{\boldsymbol{\eta}}$ vanish because the initial
position and velocity are prescribed.
At $t_2$, the prescribed conditions
$\textbf{R}(t_2)=\dot{\textbf{R}}(t_2)=\textbf{0}$
imply
\begin{equation}
\left.\mathbf W\mathbf R\right|_{t_2}=\textbf{0},
\qquad
\left.
\frac{d}{dt}(\mathbf W\mathbf R)
\right|_{t_2}=\textbf{0}.
\end{equation}
Since
$\partial\textbf{R}/\partial\ddot{\boldsymbol{q}}
=\textbf{M}$,
it follows that
\begin{equation}
\left.
\frac{d}{dt}
\bigg[
\bigg(
\frac{\partial\textbf{R}}
{\partial\ddot{\boldsymbol{q}}}
\bigg)^{\T}\mathbf W\mathbf R
\bigg]
\right|_{t_2}
=\textbf{0}.
\end{equation}
Consequently, all boundary terms vanish at both
endpoints, even though
$\boldsymbol{\eta}(t_2)$ and
$\dot{\boldsymbol{\eta}}(t_2)$ need not vanish.
The remaining $\boldsymbol{q}$-variation becomes
\begin{align}
  \textbf{0}
  =\int_{t_1}^{t_2}\boldsymbol{\eta}^{\T}
  \Bigg[
       \bigg(\frac{\partial \textbf{R}}
       {\partial \boldsymbol{q}}\bigg)^{\T}
       \mathbf W\mathbf R
       &-\frac{d}{dt}
       \bigg[
       \bigg(\frac{\partial \textbf{R}}
       {\partial \dot{\boldsymbol{q}}}\bigg)^{\T}
       \mathbf W\mathbf R
       \bigg]\notag\\
       &+\frac{d^2}{dt^2}
       \bigg[
       \bigg(\frac{\partial \textbf{R}}
       {\partial \ddot{\boldsymbol{q}}}\bigg)^{\T}
       \mathbf W\mathbf R
       \bigg]\notag\\
       &+\frac12\textbf{R}^{\T}
       \bigg[\frac{\partial \textbf{W}}
       {\partial \boldsymbol{q}}\bigg]
       \textbf{R}
       +\textbf{J}^{\T}\boldsymbol{\zeta}
  \Bigg]\,dt.
  \label{eq:q-variation-localized}
\end{align}
Since arbitrary compactly supported
$\boldsymbol{\eta}$ are admissible in the interior,
the fundamental lemma of the calculus of variations
yields the final normal equation with respect to
$\boldsymbol{q}$, \eqref{eq: normal-q};
we obtain the normal system
\eqref{eq:normal-system}.

Now suppose that
$(\mathbf{q},\boldsymbol{\lambda},\boldsymbol{\zeta})$
satisfies the normal equations \eqref{eq:normal-system}
and the prescribed endpoint conditions
\eqref{eq:endpoint-data}.
The endpoint conditions eliminate all boundary terms,
while the normal equations make the interior terms
in the first variation vanish. Hence
$\delta\mathcal{S}=0$ for every admissible variation.

Finally, consider the implication for a physical
trajectory satisfying
$\mathbf{g}(\mathbf{q})=\mathbf{0}$ and
$\mathbf{R}\equiv\mathbf{0}$.
All residual-dependent terms in the normal equations
vanish identically. In particular,
Eq.~\eqref{eq: normal-q} reduces to
$\mathbf{J}^{\mathsf T}\boldsymbol{\zeta}=\mathbf{0}$.
Since $\mathbf{J}$ has full row rank, this implies
$\boldsymbol{\zeta}=\mathbf{0}$.
Thus every sufficiently regular physical trajectory
satisfying the prescribed initial data is stationary
for the augmented residual action with
$\boldsymbol{\zeta}=\mathbf{0}$.

\end{proof}

\subsection{Relation between the formulations} \label{sec: rel-form}
\begin{theorem}[Instantaneous minimization implies global stationarity]
\label{thm:relation-between-problems}
Assume the hypotheses of Theorem~\ref{thm:instantaneous-minimum}, and let $\textbf{a}_* (t) = \boldsymbol{\ddot q} (t)$. Suppose
that $\boldsymbol{q}(t)$ satisfies the holonomic constraints and that, for every
$t\in(t_1,t_2)$,
\[
  (\textbf{a}_*(t),\boldsymbol{\lambda}_*(t))
  \in\operatorname*{arg\,min}_{(\textbf{a},\boldsymbol{\lambda})\in
  \cA(\boldsymbol{q}(t),\boldsymbol{\dot q}(t))\times\R^m}\cG(\textbf{a},\boldsymbol{\lambda}).
\]
That is, the trajectory's acceleration and its corresponding constraint force are the optimal solution to the higher order Gaussian objective function.
Then the residual
\begin{equation}
  \textbf{R}(\boldsymbol{q},\boldsymbol{\dot q},\boldsymbol{\ddot q},\boldsymbol{\lambda}_*,t)=\mathbf{0}
  \qquad\text{for every }t,
  \label{eq:R-zero-ae}
\end{equation}
and $(\boldsymbol{q},\boldsymbol{\lambda}_*,\mathbf{0})$ is stationary for the global residual action $\cS$.
\end{theorem}
\begin{proof}
Suppose first that $(\mathbf{a}_*(t),\boldsymbol{\lambda}_*(t))$
minimizes $\cG$ over the admissible set for every $t$.
Since $\mathbf g(\boldsymbol{q}(t)) = \mathbf{0}$
for every $t$, differentiating twice with respect to $t$
gives
$\mathbf{J}(\boldsymbol{q}(t))\ddot{\boldsymbol{q}}(t)
+ \mathbf{c}(\boldsymbol{q}(t),\dot{\boldsymbol{q}}(t))
= \mathbf{0}$. Theorem~\ref{thm:instantaneous-minimum} implies that the unique minimizer is precisely the admissible pair for which the residual vanishes, as long as the minimization hypothesis holds at each time. Therefore, equation
\eqref{eq:R-zero-ae} holds. Since the trajectory $\boldsymbol{q}(t)$ also satisfies the constraints $\textbf{g}(\boldsymbol{q})=\textbf{0}$ at every point in time by assumption, the converse direction of Theorem~\ref{thm:global-stationarity} applies. If we set $\boldsymbol{\zeta}=\textbf{0}$ and substitute $\textbf{R}=\mathbf{0}$ and $\textbf{g}(\boldsymbol{q})=\mathbf{0}$ into
\eqref{eq:complete-first-variation}, every term vanishes.  Hence $(\boldsymbol{q},\boldsymbol{\lambda},\textbf{0})$ is a stationary solution for the global action $\cS$.  This proves the unconditional chain
\begin{equation}
\begin{gathered}
  \text{instantaneous minimizer}
  \quad\Longleftrightarrow\quad
  \mathbf{R}=\mathbf{0},
  \\
  \mathbf{R}=\mathbf{0}\text{ along an admissible trajectory}
  \quad\Longrightarrow\quad
  (\boldsymbol{q},\boldsymbol{\lambda},\mathbf{0})
  \text{ stationary for }\cS .
\end{gathered}
\label{eq:valid-logical-chain}
\end{equation}
\end{proof}

The converse of Theorem \ref{thm:relation-between-problems} asks whether global stationarity implies instantaneous minimization along the trajectory. By Theorem \ref{thm:global-stationarity}, a stationary triple $(\boldsymbol{q},\boldsymbol{\lambda},\boldsymbol{\zeta})$ satisfies the constrained normal equations \ref{eq:normal-system}. The question is whether these equations, together with the prescribed temporal boundary conditions, force $\textbf{R}= \textbf{0}$. If they do, Theorem \ref{thm:instantaneous-minimum} identifies $(\boldsymbol{\ddot q}(t), \boldsymbol{\lambda}(t))$ as the unique instantaneous minimizer at each time. Section \ref{sec: adjoint} formulates the converse problem and explores when $\textbf{R}= \textbf{0}$ is obtained.

\section{Equivalence of Global Stationarity and Physical Dynamics} \label{sec: adjoint}

Theorem \ref{thm:relation-between-problems} establishes that every admissible physical trajectory
satisfying $\mathbf{R}=\mathbf{0}$ is stationary for the global
residual action. We now examine the converse: under what conditions
does global stationarity imply $\mathbf{R}=\mathbf{0}$? 

It is important to distinguish equivalence of equations of motion
from uniqueness of physical trajectory $\boldsymbol{q}(t)$. Our objective is to
establish that the higher-order constrained normal equations \ref{eq:normal-system} together with the relevant endpoint conditions reduce to the original second-order equations of motion represented by $\mathbf{R}=\mathbf{0}$. Even if the original second-order equations of motion admit multiple trajectories
that does not undermine
equivalence: every such trajectory would still be a physical solution.

\begin{theorem} [Sufficient condition for equivalence]
\label{thm:equivalence}
Assume that $\mathbf M=\mathbf M^{\T}\succ0$, $\mathbf W(\mathbf q)=\mathbf W(\mathbf q)^{\T}\succ0$ is twice continuously differentiable, and $\mathbf J(\mathbf q(t))$ has full row rank throughout $[t_1,t_2]$. Let $\mathbf q\in C^4$, $\boldsymbol\lambda\in C^2$, with $\mathbf M$ and $\mathbf b$ twice continuously differentiable and $\mathbf g$ three times continuously differentiable. Then every such solution of the coupled stationary equations~\eqref{eq:normal-system} satisfying
\begin{equation}
\mathbf{R}(t_2)=\dot{\mathbf{R}}(t_2)=\mathbf{0}
\label{eq:terminal-condn}
\end{equation}
also satisfies
\begin{equation}
\mathbf{R}(t)\equiv\mathbf{0},
\qquad t\in[t_1,t_2].
\end{equation}
\end{theorem}

Note again that this result does not require uniqueness of the physical
trajectory $\mathbf{q}(t)$. In this theorem we seek to establish that, any sufficiently
smooth stationary trajectory satisfying equations
\ref{eq:normal-system} imply a regular
residual evolution equation of the form
\begin{equation}
\ddot{\mathbf{R}}
=
\mathbf{F}(t,\mathbf{R},\dot{\mathbf{R}}).
\end{equation}
The coefficients in $\mathbf{F}$ may depend on the specific stationary
trajectory and its Lagrange multipliers. Two properties are sufficient:
\begin{enumerate}
\item \textit{Zero is a solution:}
\begin{equation}
\mathbf{F}(t,\mathbf{0},\mathbf{0})=\mathbf{0}.
\end{equation}
\item \textit{Uniqueness of the residual evolution:}
Solutions of the residual evolution equation are
uniquely determined by the residual and its time derivative
specified at the same temporal endpoint.
\end{enumerate}
If these properties hold, uniqueness of the residual initial-value
problem, solved backward from $t_2$, gives
\begin{equation}
\mathbf{R}(t)\equiv\mathbf{0},
\qquad t\in[t_1,t_2].
\end{equation}
The higher-order stationary trajectory consequently satisfies the
original second-order equations of motion.

\begin{proof}

The regularity and rank assumptions in the theorem ensure that all coefficients used below are continuous on $[t_1,t_2]$.
\\ \\
\noindent \emph{Step 1: Weighted residual.} Define the weighted residual
\begin{equation}
    \boldsymbol\rho = \mathbf W\mathbf R, \qquad \mathbf R = \mathbf W^{-1}\boldsymbol\rho .
    \label{eq:pf-rho-def}
\end{equation}
Since $\mathbf W$ is smooth and invertible, working with $\boldsymbol\rho$ is equivalent to working with $\mathbf R$. Because $\dot{\boldsymbol\rho} = \dot{\mathbf W}\mathbf R + \mathbf W\dot{\mathbf R}$, the terminal conditions \eqref{eq:terminal-condn}
are equivalent to $\boldsymbol\rho(t_2) = \dot{\boldsymbol\rho}(t_2) = \mathbf 0$. Equation \eqref{eq:normal-lambda}
becomes
\begin{equation}
    \mathbf J\boldsymbol\rho = \mathbf 0 .
    \label{eq:pf-Jrho}
\end{equation}
Physically, the weighted residual has no component along the constrained directions.
\\ \\
\noindent \emph{Step 2: The normal equation in terms of $\boldsymbol\rho$.} Define
\begin{equation}
    \mathbf P = \frac{\partial \mathbf R}{\partial \mathbf q}, \qquad
    \mathbf Q = \frac{\partial \mathbf R}{\partial \dot{\mathbf q}} .
    \label{eq:pf-PQ}
\end{equation}
Note that $\mathbf P$ depends on $\ddot{\mathbf q}$ and $\boldsymbol\lambda$ through $(\partial\mathbf M/\partial\mathbf q)\,\ddot{\mathbf q}$ and $\partial(\mathbf J^T\boldsymbol\lambda)/\partial\mathbf q$. From (2.2), 
independently of the choice of $\mathbf W$,
\begin{equation}
    \frac{\partial \mathbf R}{\partial \ddot{\mathbf q}} = \mathbf M .
    \label{eq:pf-dRdqdd}
\end{equation}
Since $\mathbf M$ is symmetric, $(\partial\mathbf R/\partial\ddot{\mathbf q})^T\mathbf W\mathbf R = \mathbf M\boldsymbol\rho$, and Eq. \eqref{eq: normal-q} becomes
\begin{equation}
    \mathbf P^T\boldsymbol\rho
    - \frac{d}{dt}\big(\mathbf Q^T\boldsymbol\rho\big)
    + \frac{d^2}{dt^2}\big(\mathbf M\boldsymbol\rho\big)
    + \mathbf k + \mathbf J^T\boldsymbol\zeta = \mathbf 0,
    \label{eq:pf-normal-rho}
\end{equation}
where
\begin{equation}
    k_i = \frac12\sum_{j,l} R_j\,\frac{\partial W_{jl}}{\partial q_i}\,R_l
        = \frac12\sum_{j,l,r,s} \rho_r\,(\mathbf W^{-1})_{rj}\,
          \frac{\partial W_{jl}}{\partial q_i}\,(\mathbf W^{-1})_{ls}\,\rho_s ,
    \label{eq:pf-k-def}
\end{equation}
using $R_j = \sum_r (\mathbf W^{-1})_{jr}\rho_r$ and the symmetry of $\mathbf W^{-1}$. In the mechanically weighted case $\mathbf W = \mathbf M^{-1}$, one has $\mathbf W^{-1} = \mathbf M$, and \eqref{eq:pf-k-def} reduces to
\begin{equation*}
    k_i = \frac12\sum_{j,l,r,s} \rho_r\,M_{rj}\,\frac{\partial W_{jl}}{\partial q_i}\,M_{ls}\,\rho_s .
\end{equation*}
The vector $\mathbf k$ is quadratic in $\boldsymbol\rho$ and vanishes when $\boldsymbol\rho = \mathbf 0$. Expanding the time derivatives in \eqref{eq:pf-normal-rho} gives
\begin{equation}
    \mathbf M\ddot{\boldsymbol\rho} + \mathbf C_1\dot{\boldsymbol\rho} + \mathbf C_0\boldsymbol\rho
    + \mathbf k + \mathbf J^T\boldsymbol\zeta = \mathbf 0, \qquad
    \mathbf C_1 = 2\dot{\mathbf M} - \mathbf Q^T, \quad
    \mathbf C_0 = \ddot{\mathbf M} - \dot{\mathbf Q}^T + \mathbf P^T .
    \label{eq:pf-expanded}
\end{equation}
\\
\noindent \emph{Step 3: Eliminating $\boldsymbol\zeta$.} Let $\mathbf H(t)$ be an $n\times(n-m)$ matrix whose columns form a basis for the null space of $\mathbf J(\mathbf q(t))$:
\begin{equation}
    \mathbf J\mathbf H = \mathbf 0 .
    \label{eq:pf-JH}
\end{equation}
Because $\mathbf J$ has full row rank along the trajectory, such a basis can be chosen to vary smoothly in time, for example from an orthonormal complement of the rows of $\mathbf J$. Only $\mathbf H$ itself is used below, never its time derivative. Multiplying \eqref{eq:pf-expanded} by $\mathbf H^T$ and using $\mathbf H^T\mathbf J^T = (\mathbf J\mathbf H)^T = \mathbf 0$ eliminates the unknown multiplier $\boldsymbol\zeta$:
\begin{equation}
    \mathbf H^T\mathbf M\ddot{\boldsymbol\rho}
    + \mathbf H^T\big(\mathbf C_1\dot{\boldsymbol\rho} + \mathbf C_0\boldsymbol\rho + \mathbf k\big) = \mathbf 0 .
    \label{eq:pf-projected}
\end{equation}
This gives $n-m$ equations. The remaining $m$ equations come from differentiating \eqref{eq:pf-Jrho} twice in time:
\begin{equation}
    \mathbf J\ddot{\boldsymbol\rho} + 2\dot{\mathbf J}\dot{\boldsymbol\rho} + \ddot{\mathbf J}\boldsymbol\rho = \mathbf 0 .
    \label{eq:pf-Jrho-ddot}
\end{equation}
\\
\noindent \emph{Step 4: Invertibility of the leading matrix.} Equations \eqref{eq:pf-projected} and \eqref{eq:pf-Jrho-ddot} together form $n$ equations for $\ddot{\boldsymbol\rho}$ with the $n\times n$ leading matrix
\begin{equation}
    \mathbf K(t) =
    \begin{pmatrix}
        \mathbf H^T\mathbf M \\
        \mathbf J
    \end{pmatrix} .
    \label{eq:pf-K-def}
\end{equation}
Suppose $\mathbf K\mathbf y = \mathbf 0$. The second block row gives
\begin{equation}
    \mathbf J\mathbf y = \mathbf 0,
    \label{eq:pf-Jy}
\end{equation}
so $\mathbf y = \mathbf H\mathbf u$ for some $\mathbf u$. The first block row then gives
\begin{equation}
    \mathbf H^T\mathbf M\mathbf H\,\mathbf u = \mathbf 0 .
    \label{eq:pf-HMH}
\end{equation}
Since $\mathbf M \succ 0$ and $\mathbf H$ has full column rank, $\mathbf H^T\mathbf M\mathbf H$ is positive definite, so
\begin{equation}
    \mathbf u = \mathbf 0, \qquad \mathbf y = \mathbf 0 .
    \label{eq:pf-u-zero}
\end{equation}
Hence $\mathbf K(t)$ is invertible for every $t \in [t_1,t_2]$. Note that $\mathbf K$ does not involve $\mathbf W$.
\\ \\
\noindent \emph{Step 5: The residual evolution equation.} Solving \eqref{eq:pf-projected}--\eqref{eq:pf-Jrho-ddot} for $\ddot{\boldsymbol\rho}$ gives
\begin{equation}
    \ddot{\boldsymbol\rho} = \mathbf F_\rho,
    \label{eq:pf-rho-ode}
\end{equation}
\begin{equation}
    \mathbf F_\rho = -\mathbf K^{-1}
    \begin{pmatrix}
        \mathbf H^T\big(\mathbf C_1\dot{\boldsymbol\rho} + \mathbf C_0\boldsymbol\rho + \mathbf k\big) \\
        2\dot{\mathbf J}\dot{\boldsymbol\rho} + \ddot{\mathbf J}\boldsymbol\rho
    \end{pmatrix} .
    \label{eq:pf-F-rho}
\end{equation}
Equation \eqref{eq:pf-rho-ode} is not a closed equation for $\boldsymbol\rho$. The coefficients $\mathbf M$, $\mathbf H$, $\mathbf J$, $\mathbf C_1$, $\mathbf C_0$, $\mathbf W^{-1}$ and $\partial\mathbf W/\partial\mathbf q$ depend on $\mathbf q$, $\dot{\mathbf q}$, $\ddot{\mathbf q}$ and $\boldsymbol\lambda$. We therefore evaluate the coefficients along one fixed trajectory, as follows.
\\ \\
\noindent \emph{Step 6: Freezing the coefficients along a stationary trajectory.} Consider an arbitrary stationary trajectory $(\mathbf q_*(t),\boldsymbol\lambda_*(t),\boldsymbol\zeta_*(t))$ satisfying \eqref{eq:normal-g}-\eqref{eq: normal-q} and the terminal conditions \eqref{eq:terminal-condn}. We do not assume that its corresponding weighted residual $\boldsymbol\rho_*(t)$ vanishes. Evaluate the matrices $\mathbf M$, $\mathbf H$, $\mathbf J$, $\mathbf C_1$, $\mathbf C_0$, $\mathbf W^{-1}$ and the third-order tensor $\partial\mathbf W/\partial\mathbf q$ along this trajectory. They become known functions of time, which we denote by a subscript $*$. Keeping $\boldsymbol\rho$ and $\dot{\boldsymbol\rho}$ as variables, we obtain the residual equation
\begin{subequations}
\label{eq:pf-frozen}
\begin{equation}
    \ddot{\boldsymbol\rho} = \mathbf F_{\rho,*}(t,\boldsymbol\rho,\dot{\boldsymbol\rho})
    = -\mathbf K_*^{-1}(t)
    \begin{pmatrix}
        \mathbf H_*^T(t)\big(\mathbf C_{1*}(t)\,\dot{\boldsymbol\rho} + \mathbf C_{0*}(t)\,\boldsymbol\rho + \mathbf k_*(t,\boldsymbol\rho)\big) \\
        2\dot{\mathbf J}_*(t)\,\dot{\boldsymbol\rho} + \ddot{\mathbf J}_*(t)\,\boldsymbol\rho
    \end{pmatrix},
    \label{eq:pf-frozen-ode}
\end{equation}
with
\begin{equation}
    k_{*,i}(t,\boldsymbol\rho) = \frac12\sum_{j,l,r,s} \rho_r\,(\mathbf W_*^{-1})_{rj}(t)\,
    \frac{\partial W_{jl}}{\partial q_i}\big(\mathbf q_*(t)\big)\,(\mathbf W_*^{-1})_{ls}(t)\,\rho_s .
    \label{eq:pf-frozen-k}
\end{equation}
\end{subequations}
By construction, the actual weighted residual $\boldsymbol\rho_*(t)$ satisfies \eqref{eq:pf-frozen-ode}.

Under the stated assumptions, all frozen coefficients are continuous on the closed interval $[t_1,t_2]$. Moreover, $\mathbf K_*(t)$ is continuous and invertible on this closed interval, so $\det\mathbf K_*(t)$ is bounded away from zero, and $\mathbf K_*^{-1}(t)$ is also continuous. The right-hand side of \eqref{eq:pf-frozen-ode} is therefore linear in $\dot{\boldsymbol\rho}$ and the sum of a linear and a quadratic term in $\boldsymbol\rho$, with continuous time-dependent coefficients. It is continuously differentiable in $(\boldsymbol\rho,\dot{\boldsymbol\rho})$, and hence locally Lipschitz. By the Picard--Lindel\"of theorem, solutions of \eqref{eq:pf-frozen-ode} are uniquely determined by the values of $\boldsymbol\rho$ and $\dot{\boldsymbol\rho}$ at a single time. Here we prescribe them at $t_2$ and integrate backward.

This uniqueness depends on the smoothness of the right-hand side at $\boldsymbol\rho = \dot{\boldsymbol\rho} = \mathbf 0$. A nonlinearity that is not Lipschitz there, such as $\rho^{1/3}$, would admit nonzero solutions with zero data. No such term appears in \eqref{eq:pf-frozen-ode}.
\\ \\
\noindent \emph{Step 7: Same-endpoint data versus two-point data.} The uniqueness used here applies only when both $\boldsymbol\rho$ and $\dot{\boldsymbol\rho}$ are prescribed at the same endpoint, which makes it an initial-value problem integrated backward in time. It does not extend to two-point boundary-value problems with residual conditions prescribed at different endpoints. Even a linear homogeneous second-order equation may have nonzero solutions that vanish at both endpoints as discussed later in the manuscript; Appendix \ref{app:boundary_conditions} gives an example.
\\ \\
\noindent \emph{Step 8: Conclusion.} Every term in \eqref{eq:pf-frozen-ode} vanishes when $\boldsymbol\rho = \dot{\boldsymbol\rho} = \mathbf 0$, so
\begin{equation}
    \mathbf F_{\rho,*}(t,\mathbf 0,\mathbf 0) = \mathbf 0 .
    \label{eq:pf-F-zero}
\end{equation}
The terminal conditions in \eqref{eq:terminal-condn}
are equivalent, by Step~1, to
\begin{equation}
    \boldsymbol\rho(t_2) = \mathbf 0, \qquad \dot{\boldsymbol\rho}(t_2) = \mathbf 0 .
    \label{eq:pf-rho-terminal}
\end{equation}
Two functions now satisfy \eqref{eq:pf-frozen-ode} with the terminal data \eqref{eq:pf-rho-terminal}: 1. the actual weighted residual $\boldsymbol\rho_*(t)$ by construction for specified terminal conditions and 2. the zero function $\boldsymbol\rho_0(t) \equiv \mathbf 0$, by \eqref{eq:pf-F-zero}.
By uniqueness of the initial(terminal)-value problem, they must coincide:
\begin{equation}
    \boldsymbol\rho_*(t) = \boldsymbol\rho_0(t) \equiv \mathbf 0, \qquad t \in [t_1,t_2] .
    \label{eq:pf-rho-zero}
\end{equation}
Since $\mathbf W$ is invertible,
\begin{equation}
    \mathbf R_*(t) = \mathbf W_*^{-1}(t)\,\boldsymbol\rho_*(t) \equiv \mathbf 0 .
    \label{eq:pf-R-zero}
\end{equation}
The stationary trajectory was arbitrary, so every sufficiently regular stationary trajectory satisfying terminal condition \eqref{eq:terminal-condn}
has zero residual and therefore obeys the original second-order constrained equations of motion. This conclusion does not require uniqueness of the physical trajectory $\mathbf q(t)$: several physical trajectories may satisfy the prescribed data. The theorem shows only that every admissible stationary trajectory with these terminal residual conditions is a physical trajectory.
\end{proof}

\begin{corollary}[Recovery of the physical initial-value problem]
\label{cor:physical-ivp}
Under the hypotheses of Theorem~\ref{thm:equivalence}, prescribe compatible physical initial data $\mathbf q(t_1)=\mathbf q_1$ and $\dot{\mathbf q}(t_1)=\mathbf v_1$. In the augmented residual action~\eqref{eq:residual-action}, leave the terminal position and velocity free, so that the corresponding independent endpoint variations give the natural terminal conditions. Every sufficiently regular stationary trajectory then satisfies $\mathbf R\equiv\mathbf0$. If the constrained physical initial-value problem has a solution on $[t_1,t_2]$ and is unique for those initial data, it is the unique stationary physical trajectory, with its associated reaction multiplier.
\end{corollary}

\begin{proof}
The first variation has endpoint terms $[\boldsymbol\eta^{\T}\mathbf B_0+\dot{\boldsymbol\eta}^{\T}\mathbf B_1]_{t_1}^{t_2}$, where $\mathbf B_1=\mathbf M\mathbf W\mathbf R$ and $\mathbf B_0=(\partial\mathbf R/\partial\dot{\mathbf q})^{\T}\mathbf W\mathbf R-\frac{d}{dt}(\mathbf M\mathbf W\mathbf R)$. Fixing the initial state removes the terms at $t_1$. Since the terminal variations are independent in the augmented formulation, stationarity yields $\mathbf B_1(t_2)=\mathbf B_0(t_2)=\mathbf0$. Invertibility of $\mathbf M\mathbf W$ gives $\mathbf R(t_2)=\mathbf0$, and then $\mathbf B_0(t_2)=\mathbf0$ gives $\dot{\mathbf R}(t_2)=\mathbf0$. Theorem~\ref{thm:equivalence} implies $\mathbf R\equiv\mathbf0$; existence and uniqueness of the constrained physical initial-value problem establish the remaining conclusion. The natural-endpoint derivation is also given in Appendix~\ref{app:mixed_temporal_conditions}.
\end{proof}

\section{Equivalence Under Two-Point Boundary Conditions}

We now examine the equivalence between variational
formulations and the original equations of motion when
conditions are prescribed at two temporal endpoints.
The essential distinction is between uniqueness of a
physical trajectory and equivalence of the equations of
motion. This distinction is particularly important when
comparing classical Hamilton's principle with the
higher-order residual variational formulation.

\subsection{Physical initial-value problem}

Consider a mechanical system governed by the
second-order equations of motion
\begin{equation}
\mathbf{R}
(\mathbf{q},\dot{\mathbf{q}},\ddot{\mathbf{q}},
\boldsymbol{\lambda},t)
=\mathbf{0},
\end{equation}
together with the holonomic constraints
$\mathbf{g}(\mathbf{q})=\mathbf{0}$.
Suppose that the initial position and velocity are prescribed:
\begin{equation}
\mathbf{q}(t_1)=\mathbf{q}_1,
\qquad
\dot{\mathbf{q}}(t_1)=\mathbf{v}_1.
\end{equation}
Under the standard regularity and constraint-compatibility
assumptions, this initial-value problem (IVP) has a unique
solution, denoted by $\mathbf{q}_*(t)$.
We use the endpoint positions of this solution,
\begin{equation}
\mathbf{q}(t_1)=\mathbf{q}_*(t_1),
\qquad
\mathbf{q}(t_2)=\mathbf{q}_*(t_2),
\end{equation}
to formulate the corresponding two-point boundary-value
problems (BVPs) in the discussion to follow.

\subsection{Classical Hamilton's principle}

For a conservative mechanical system admitting the
classical Lagrangian $L=T-V$, Hamilton's principle
considers the action
\begin{equation}
S_H[\mathbf{q}]
=
\int_{t_1}^{t_2}
L(\mathbf{q},\dot{\mathbf{q}},t)\,dt
\end{equation}
with prescribed endpoint positions.
Stationarity of this action gives the original
second-order Euler--Lagrange equations of motion. Since the physical IVP solution $\mathbf{q}_*(t)$
satisfies these equations and the prescribed endpoint
positions, it is necessarily a stationary trajectory
of Hamilton's action.
However, the two-point BVP may admit additional
stationary trajectories connecting the same endpoints.
These generally correspond to different initial
velocities and therefore do not contradict the uniqueness
of the original IVP.
The crucial observation is that every stationary
trajectory of the classical Hamilton action satisfies
the original second-order equations of motion.
Consequently, equivalence between Hamilton's principle
and the Euler--Lagrange equations holds even when
the BVP admits multiple solutions.

Thus, equivalence of the variational principle and
the equations of motion does not require uniqueness
of the physical trajectory $\mathbf{q}(t)$.

\subsection{Higher-order residual variational formulation}

Consider the mass-weighted residual action
\begin{equation}
S_R[\mathbf{q},\boldsymbol{\lambda}]
=
\frac{1}{2}
\int_{t_1}^{t_2}
\mathbf{R}^{T}\mathbf{W}\mathbf{R}\,dt,
\qquad
\mathbf{W}\succ0,
\end{equation}
subject to the holonomic constraints.
Say, we prescribe endpoint positions corresponding to
the known physical IVP solution:
\begin{equation}
\mathbf{q}(t_1)=\mathbf{q}_*(t_1),
\qquad
\mathbf{q}(t_2)=\mathbf{q}_*(t_2).
\end{equation}
Also consider homogeneous residual conditions
at the two endpoints:
\begin{equation}
\mathbf{R}(t_1)=\mathbf{0},
\qquad
\mathbf{R}(t_2)=\mathbf{0}.
\end{equation}

Stationarity of the residual action leads to the
higher-order constrained normal equations derived
in Section~2, rather than directly to the original
second-order equations of motion. Consequently, two distinct issues arise.

\paragraph{1. Nonuniqueness of physical trajectories.}

Suppose that every stationary trajectory satisfying
the specified boundary conditions has
\begin{equation}
\mathbf{R}(t)\equiv\mathbf{0}.
\end{equation}
Even then, multiple physical trajectories may connect
the prescribed endpoint positions. These trajectories
may have different initial velocities and need not
coincide with the particular IVP solution
$\mathbf{q}_*(t)$.
This is precisely the same nonuniqueness encountered
in classical Hamilton's principle. It does not
undermine equivalence with the original equations
of motion, since every such trajectory is physical.

\paragraph{2. Nonzero-residual stationary trajectories.}

The higher-order normal equations may also admit
stationary trajectories satisfying
\begin{equation}
\mathbf{R}(t_1)=\mathbf{R}(t_2)=\mathbf{0},
\end{equation}
while
\begin{equation}
\mathbf{R}(t)\neq\mathbf{0}
\end{equation}
at intermediate times.
Such trajectories satisfy the higher-order
stationarity equations but do not satisfy the
original second-order equations of motion.
This is the fundamental distinction from classical
Hamilton's principle. The zero-residual conditions
at opposite endpoints define a two-point BVP for
the residual and do not, in general, guarantee
that the residual vanishes throughout the interval.
Additional conditions ensuring uniqueness of the
zero-residual solution are therefore required to
establish full equivalence of the higher-order
stationarity equations with the original equations
of motion.

\subsection{Global minimization versus stationarity}

An additional distinction arises because the
residual action is nonnegative.
The prescribed endpoint positions are taken from
the physical IVP solution $\mathbf{q}_*(t)$.
By construction, this trajectory satisfies
\begin{equation}
\mathbf{R}[\mathbf{q}_*](t)\equiv\mathbf{0},
\end{equation}
together with the constraints and all prescribed
endpoint conditions.
Consequently,
\begin{equation}
S_R[\mathbf{q}_*,\boldsymbol{\lambda}_*]=0.
\end{equation}
Since $\mathbf{W}\succ0$, every admissible
trajectory satisfies
\begin{equation}
S_R[\mathbf{q},\boldsymbol{\lambda}]
\geq0.
\end{equation}
Therefore, the known physical trajectory is a
global minimizer of the residual action.
Furthermore, every global minimizer must have
zero action and consequently satisfy
\begin{equation}
\mathbf{R}(t)\equiv\mathbf{0},
\end{equation}
assuming the residual is continuous.
Thus, for boundary conditions compatible with at
least one physical trajectory, global minimization
of the residual action is equivalent to satisfying
the original equations of motion.
This conclusion does not require uniqueness of
the physical trajectory or uniqueness of the BVP.
However, the higher-order residual action may
possess other stationary trajectories with nonzero
residual. Such trajectories are not global
minimizers.

Hence, global minimization and stationarity must
be distinguished in the higher-order formulation.

\subsection{Meaning of equivalence}

The comparison establishes two distinct questions
when relating a variational BVP to a physical IVP.

The first is whether the variational formulation
uniquely reproduces the particular physical
trajectory selected by the initial position and
velocity. Neither classical Hamilton's principle
nor the higher-order residual formulation guarantees
this when only endpoint positions are specified.
Different initial velocities may generate different
physical trajectories connecting the same endpoints.
This is a question of BVP uniqueness, not
equivalence of equations of motion.

The second question is whether every stationary
trajectory satisfies the original equations of motion.
For classical Hamilton's principle, the stationary
equations are precisely the Euler--Lagrange
equations, so this equivalence holds independently
of BVP uniqueness.
For the higher-order residual formulation, the
stationary equations are higher order and may
admit nonzero-residual solutions. Consequently,
full equivalence requires an additional argument
excluding such stationary branches.

In summary, the higher-order formulation has two
potential sources of nonuniqueness: multiple
physical trajectories connecting the same endpoints,
and additional nonphysical stationary trajectories
with nonzero residual. Only the second represents
an obstruction to equivalence with the original
equations of motion.
For compatible endpoint data, global minimization
of the nonnegative residual action recovers the
original equations of motion without requiring
trajectory uniqueness. For global stationarity,
however, equivalence depends on excluding
nonzero-residual stationary branches through
appropriate residual uniqueness conditions.

\section{Alternative Endpoint Conditions and Equivalence}

The boundary terms arising from integration by parts in the first variation of the residual action can be written as
\begin{equation}
\left[
\boldsymbol{\eta}^{T}\mathbf{B}_0
+
\dot{\boldsymbol{\eta}}^{T}\mathbf{B}_1
\right]_{t_1}^{t_2},
\end{equation}
where
\begin{equation}
\begin{aligned}
\mathbf{B}_0
&=
\left(
\frac{\partial\mathbf{R}}
{\partial\dot{\mathbf{q}}}
\right)^{T}\mathbf{W}\mathbf{R}
-
\frac{d}{dt}(\mathbf{M}\mathbf{W}\mathbf{R}),\\
\mathbf{B}_1
&=\mathbf{M}\mathbf{W}\mathbf{R}.
\end{aligned}
\end{equation}

For the mechanical weighting $\mathbf{W}=\mathbf{M}^{-1}$,
these reduce to
\begin{equation}
\mathbf{B}_0
=
\left(
\frac{\partial\mathbf{R}}
{\partial\dot{\mathbf{q}}}
\right)^{T}\mathbf{M}^{-1}\mathbf{R}
-\dot{\mathbf{R}},
\qquad
\mathbf{B}_1=\mathbf{R}.
\end{equation}

The higher-order equations require four independent
temporal conditions per unconstrained generalized coordinate.
To recover the original second-order dynamics without
overprescribing the physical problem, two conditions
should determine the physical trajectory, while the
remaining two should control the residual.

Several endpoint combinations eliminate the boundary
terms. Three important possibilities are:

\begin{enumerate}
\item \textbf{Physical initial data and terminal residual data:}
\begin{equation}
\mathbf{q}(t_1)=\mathbf{q}_1,\quad
\dot{\mathbf{q}}(t_1)=\mathbf{v}_1,\quad
\mathbf{R}(t_2)=\dot{\mathbf{R}}(t_2)=\mathbf{0}.
\end{equation}
This is the formulation adopted in Theorem~2.2.
Theorem~3.1 establishes that the residual vanishes
throughout the interval, thereby recovering the unique
physical IVP solution.

\item \textbf{Physical terminal data and initial residual data:}
\begin{equation}
\mathbf{R}(t_1)=\dot{\mathbf{R}}(t_1)=\mathbf{0},\quad
\mathbf{q}(t_2)=\mathbf{q}_2,\quad
\dot{\mathbf{q}}(t_2)=\mathbf{v}_2.
\end{equation}
The same residual uniqueness argument applies,
with the residual Cauchy data specified at $t_1$.

\item \textbf{Two-point position and residual data:}
\begin{equation}
\mathbf{q}(t_1)=\mathbf{q}_1,\quad
\mathbf{q}(t_2)=\mathbf{q}_2,\quad
\mathbf{R}(t_1)=\mathbf{R}(t_2)=\mathbf{0}.
\end{equation}
These conditions also eliminate the boundary terms.
However, the residual now satisfies a two-point
boundary-value problem, which may admit nonzero
solutions in the interior. Equivalence therefore
requires an additional residual uniqueness condition.
Even when the residual vanishes identically, multiple
physical trajectories may connect the prescribed
positions, as in classical Hamilton's principle.
\end{enumerate}

Other combinations involving prescribed velocities
and mixed residual conditions are possible, but must
be checked directly against the boundary terms.
For constrained systems, the count of independent
conditions must also account for the holonomic
constraints.

Thus, two separate requirements govern the choice
of endpoint conditions: elimination of the variational
boundary terms and uniqueness of the zero-residual
solution. The first yields the higher-order normal
equations; the second establishes their equivalence
with the original second-order equations of motion.

The rigid-rod pendulum with linear drag in Appendix~\ref{app:pendulum} illustrates these two formulations explicitly: pointwise minimization recovers the physical acceleration and constraint reaction, whereas the integrated action admits a higher-order residual equation whose zero-residual branch is selected by appropriate terminal conditions.

\section{Conclusion}

Hamilton's principle of stationary action and Gauss' principle
of least constraint describe classical mechanics through
distinct variational constructions: stationarity over
trajectories and instantaneous minimization over admissible
accelerations. We have established a bridge between these
perspectives through a common quadratic force-balance
residual, applicable to smooth, ideal, scleronomically
constrained mechanical systems, including velocity-dependent
dissipative forces.

The instantaneous minimization problem uniquely recovers
the physical acceleration and constraint reaction for any
symmetric positive-definite weight matrix $\mathbf W$.
Time integration of the same residual density instead
produces higher-order stationary equations containing the
physical dynamics as a zero-residual branch. We have proved
that suitable residual conditions imposed at a common
temporal endpoint eliminate nonphysical stationary branches,
thereby recovering the original equations of motion.
This equivalence must be distinguished from uniqueness
of trajectories under two-point boundary conditions.

Although the physical dynamics are recovered independently
of the particular positive-definite weight, the choice
$\mathbf W=\mathbf M^{-1}$ is distinguished in two ways.
First, eliminating the reaction multipliers from the
instantaneous residual objective recovers the classical
Gauss functional up to an acceleration-independent term
at fixed configuration and velocity. Second, inverse-mass
weighting provides a natural coordinate-invariant quadratic
form because the residual transforms as a generalized-force
covector and $\mathbf M^{-1}$ as a contravariant metric.
Other coordinate-consistent weights remain possible.

Thus, the proposed framework does not identify Hamilton's
and Gauss' original functionals as identical. Rather, it
connects instantaneous least-constraint minimization with
trajectory-level stationary action through a common
residual formulation, with equivalence to physical dynamics
established under explicit mathematical and endpoint
conditions.
\\ \\
\noindent \textbf{Use of generative AI.} During the preparation of this manuscript, the authors used OpenAI’s ChatGPT and Anthropic’s Claude to assist with language editing, organization, refinement of mathematical exposition (including drafting revised text for parts of the proofs), identification of derivations requiring further clarification, and review of the manuscript’s positioning relative to prior literature. All mathematical arguments, equations, citations, interpretations, and conclusions were independently reviewed and verified by the authors, who take full responsibility for the final content of the manuscript. Generative AI was not used to generate research data or make decisions regarding the scientific conclusions.

\bibliographystyle{unsrtnat}
\bibliography{references}

\appendix 

\section{Relation to the Classical Gauss Principle}
\label{app:gauss-p}

Here, we compare the classical Gauss principle of least constraint and relate it to the higher-order
formulation. The classical Gauss principle and the pointwise residual problem produce the same
constrained acceleration and reaction force. However, the two functions have different objectives:
classical Gauss minimizes the impressed-force residual over $\mathbf{a}$, while the higher-order formulation
includes the Lagrange multiplier $\boldsymbol{\lambda}$ inside $\mathbf{R}$.

\begin{lemma}[Equivalence of the Gauss--KKT and pointwise residual formulations]
Fix $(\mathbf{q},\dot{\mathbf{q}},t)$,
and suppose that $\mathbf{M}=\mathbf{M}^{T}\succ 0$, $\mathbf{W}=\mathbf{W}^{T}\succ 0$,
and $\mathbf{J}$ has full row rank. Consider the classical
Gauss problem
\begin{equation}
\min_{\mathbf{a}}\ \frac12(\mathbf{M}\mathbf{a}-\mathbf{b})^{T}
\mathbf{M}^{-1}(\mathbf{M}\mathbf{a}-\mathbf{b})
\qquad\text{subject to}\qquad \mathbf{J}\mathbf{a}+\mathbf{c}=\mathbf{0},
\end{equation}
and the pointwise residual problem
\begin{equation}
\min_{\mathbf{a},\boldsymbol{\lambda}}\ \frac12\mathbf{R}(\mathbf{a},\boldsymbol{\lambda})^{T}
\mathbf{W}\mathbf{R}(\mathbf{a},\boldsymbol{\lambda})
\qquad\text{subject to}\qquad \mathbf{J}\mathbf{a}+\mathbf{c}=\mathbf{0},
\end{equation}
where
\begin{equation}
\mathbf{R}(\mathbf{a},\boldsymbol{\lambda})
=\mathbf{M}\mathbf{a}-\mathbf{b}-\mathbf{J}^{T}\boldsymbol{\lambda}.
\end{equation}
Then the unique Gauss minimizer and the unique pointwise residual minimizer determine the same
acceleration and constraint reaction. More precisely, $(\mathbf{a},\boldsymbol{\gamma})$ satisfies the KKT equations for the
Gauss problem if and only if $(\mathbf{a},\boldsymbol{\lambda})$ is the pointwise residual minimizer with
$\boldsymbol{\lambda}=-\boldsymbol{\gamma}$. In either formulation, the solution satisfies
\begin{equation}
\mathbf{R}(\mathbf{a},\boldsymbol{\lambda})=\mathbf{0},
\qquad \mathbf{J}\mathbf{a}+\mathbf{c}=\mathbf{0}.
\end{equation}
\end{lemma}

\begin{proof}
Fix $(\mathbf{q},\dot{\mathbf{q}},t)$. The classical Gauss problem is
\begin{equation}
\min_{\mathbf{a}}\ \frac12(\mathbf{M}\mathbf{a}-\mathbf{b})^{T}
\mathbf{M}^{-1}(\mathbf{M}\mathbf{a}-\mathbf{b})
\qquad\text{subject to}\qquad \mathbf{J}\mathbf{a}+\mathbf{c}=\mathbf{0}.
\end{equation}
Introducing a KKT multiplier $\boldsymbol{\gamma}$ gives
\begin{equation}
\mathbf{M}\mathbf{a}-\mathbf{b}+\mathbf{J}^{T}\boldsymbol{\gamma}=\mathbf{0},
\qquad \mathbf{J}\mathbf{a}+\mathbf{c}=\mathbf{0}.
\end{equation}
Suppose first that $(\mathbf{a},\boldsymbol{\gamma})$ satisfies these KKT equations. Define
$\boldsymbol{\lambda}=-\boldsymbol{\gamma}$. Then
\begin{equation}
\mathbf{R}(\mathbf{a},\boldsymbol{\lambda})
=\mathbf{M}\mathbf{a}-\mathbf{b}-\mathbf{J}^{T}\boldsymbol{\lambda}
=\mathbf{M}\mathbf{a}-\mathbf{b}+\mathbf{J}^{T}\boldsymbol{\gamma}=\mathbf{0}.
\end{equation}
Consequently,
\begin{equation}
G(\mathbf{a},\boldsymbol{\lambda})
=\frac12\mathbf{R}(\mathbf{a},\boldsymbol{\lambda})^{T}
\mathbf{W}\mathbf{R}(\mathbf{a},\boldsymbol{\lambda})=0.
\end{equation}
Since $\mathbf{W}\succ 0$, we have $G\geq 0$ for every admissible
$(\mathbf{a},\boldsymbol{\lambda})$; hence $(\mathbf{a},\boldsymbol{\lambda})$ is a global minimizer of the
pointwise residual problem.

Conversely, let $(\mathbf{a},\boldsymbol{\lambda})$ be the unique minimizer of the pointwise residual problem. This minimizer
satisfies
\begin{equation}
\mathbf{R}(\mathbf{a},\boldsymbol{\lambda})=\mathbf{0},
\qquad \mathbf{J}\mathbf{a}+\mathbf{c}=\mathbf{0}.
\end{equation}
Therefore,
\begin{equation}
\mathbf{M}\mathbf{a}-\mathbf{b}-\mathbf{J}^{T}\boldsymbol{\lambda}=\mathbf{0}.
\end{equation}
Setting $\boldsymbol{\gamma}=-\boldsymbol{\lambda}$ gives
\begin{equation}
\mathbf{M}\mathbf{a}-\mathbf{b}+\mathbf{J}^{T}\boldsymbol{\gamma}=\mathbf{0},
\qquad \mathbf{J}\mathbf{a}+\mathbf{c}=\mathbf{0},
\end{equation}
which are precisely the KKT equations for the classical Gauss problem.

Thus, under the stated positive-definiteness and rank assumptions, the Gauss--KKT solution
and the pointwise residual minimizer determine the same acceleration and constraint reaction, with
the multiplier convention $\boldsymbol{\lambda}=-\boldsymbol{\gamma}$.
\end{proof}

\begin{lemma}[Functional reduction to the classical Gauss objective]
Under the assumptions of Lemma~A.1, suppose additionally that
$\mathbf{W}=\mathbf{M}^{-1}$. For every admissible acceleration
$\mathbf{a}\in\mathcal{A}(\mathbf{q},\dot{\mathbf{q}})$, define the reduced
residual functional by minimizing over the reaction multiplier:
\begin{equation}
G_{\mathrm{red}}(\mathbf{a})
:=\min_{\boldsymbol{\lambda}\in\mathbb{R}^{m}}
G(\mathbf{a},\boldsymbol{\lambda}).
\end{equation}
Then
\begin{equation}
G_{\mathrm{red}}(\mathbf{a})
=G_{\mathrm{Gauss}}(\mathbf{a})-C,
\end{equation}
where
\begin{equation}
G_{\mathrm{Gauss}}(\mathbf{a})
:=\frac12(\mathbf{M}\mathbf{a}-\mathbf{b})^{T}
\mathbf{M}^{-1}(\mathbf{M}\mathbf{a}-\mathbf{b})
\end{equation}
and
\begin{equation}
C:=\frac12
(\mathbf{c}+\mathbf{J}\mathbf{M}^{-1}\mathbf{b})^{T}
(\mathbf{J}\mathbf{M}^{-1}\mathbf{J}^{T})^{-1}
(\mathbf{c}+\mathbf{J}\mathbf{M}^{-1}\mathbf{b})
\end{equation}
is independent of $\mathbf{a}$ at the fixed state. Consequently, the reduced
residual functional and the classical Gauss functional have the same minimizer
over the admissible acceleration space.
\end{lemma}

\begin{proof}
At fixed $(\mathbf{q},\dot{\mathbf{q}},t)$, write
$\mathbf{d}:=\mathbf{M}\mathbf{a}-\mathbf{b}$, so that
\begin{equation}
G(\mathbf{a},\boldsymbol{\lambda})
=\frac12(\mathbf{d}-\mathbf{J}^{T}\boldsymbol{\lambda})^{T}
\mathbf{M}^{-1}(\mathbf{d}-\mathbf{J}^{T}\boldsymbol{\lambda}).
\end{equation}
For fixed $\mathbf{a}$, stationarity with respect to $\boldsymbol{\lambda}$ yields
\begin{equation}
\mathbf{J}\mathbf{M}^{-1}
(\mathbf{d}-\mathbf{J}^{T}\boldsymbol{\lambda})=\mathbf{0}.
\end{equation}
Because $\mathbf{J}$ has full row rank and $\mathbf{M}\succ0$,
$\mathbf{J}\mathbf{M}^{-1}\mathbf{J}^{T}$ is positive definite.
Thus the unique minimizing multiplier is
\begin{equation}
\boldsymbol{\lambda}_{\mathrm{red}}(\mathbf{a})
=(\mathbf{J}\mathbf{M}^{-1}\mathbf{J}^{T})^{-1}
\mathbf{J}\mathbf{M}^{-1}\mathbf{d}.
\end{equation}
Substitution into the quadratic functional gives
\begin{align}
G_{\mathrm{red}}(\mathbf{a})
={}&\frac12\mathbf{d}^{T}\mathbf{M}^{-1}\mathbf{d} \\
&-\frac12(\mathbf{J}\mathbf{M}^{-1}\mathbf{d})^{T}
(\mathbf{J}\mathbf{M}^{-1}\mathbf{J}^{T})^{-1}
(\mathbf{J}\mathbf{M}^{-1}\mathbf{d}).
\end{align}
Now impose acceleration admissibility:
$\mathbf{J}\mathbf{a}+\mathbf{c}=\mathbf{0}$. It follows that
\begin{equation}
\mathbf{J}\mathbf{M}^{-1}\mathbf{d}
=\mathbf{J}\mathbf{a}-\mathbf{J}\mathbf{M}^{-1}\mathbf{b}
=-\mathbf{c}-\mathbf{J}\mathbf{M}^{-1}\mathbf{b}.
\end{equation}
Since the state is fixed, the right-hand side is independent of the
admissible acceleration $\mathbf{a}$. Hence the second term in
$G_{\mathrm{red}}$ is the constant $C$, while the first is precisely
$G_{\mathrm{Gauss}}(\mathbf{a})$. Therefore
\begin{equation}
G_{\mathrm{red}}(\mathbf{a})
=G_{\mathrm{Gauss}}(\mathbf{a})-C
\qquad\text{for every}\quad
\mathbf{a}\in\mathcal{A}(\mathbf{q},\dot{\mathbf{q}}).
\end{equation}
The word ``constant" here refers to variations of $\mathbf a$ at fixed $(\mathbf q,\dot{\mathbf q},t)$. Along a trajectory, $C=C(\mathbf q,\dot{\mathbf q},t)$ generally varies with the state, and its time integral need not be a variationally irrelevant constant or endpoint term. Thus, this instantaneous functional identity does not identify the time-integrated reduced residual action with a time integral of the classical Gauss objective as a variational problem.\par
Subtracting a constant does not change the minimizing acceleration, so
\begin{equation}
\operatorname*{arg\,min}_{\mathbf{a}\in\mathcal{A}}
G_{\mathrm{red}}(\mathbf{a})
=
\operatorname*{arg\,min}_{\mathbf{a}\in\mathcal{A}}
G_{\mathrm{Gauss}}(\mathbf{a}).
\end{equation}
This proves the functional-level equivalence.
\end{proof}

\noindent \textbf{Role of the Weight Matrix in the Residual and Gauss Formulations}
\\ \\
Lemmas A.1 and A.2 clarify the role of the weight matrix
$\mathbf W$ in the residual formulation and its relation
to classical Gauss' principle.

In the instantaneous residual formulation, minimization
is performed over both the admissible acceleration
$\mathbf a$ and the constraint reaction multiplier
$\boldsymbol\lambda$. Under the assumptions of
Lemma A.1, there exists a unique admissible pair satisfying
\begin{equation}
\mathbf R
=
\mathbf M\mathbf a-\mathbf b
-\mathbf J^T\boldsymbol\lambda
=\mathbf 0.
\end{equation}
For any symmetric positive-definite $\mathbf W$,
\begin{equation}
G(\mathbf a,\boldsymbol\lambda)
=\frac12\mathbf R^T\mathbf W\mathbf R
\geq 0,
\end{equation}
with equality if and only if $\mathbf R=\mathbf 0$.
Consequently, the unique minimizing acceleration and
constraint reaction are independent of the particular
choice of $\mathbf W$.

In contrast, classical Gauss' principle minimizes the
deviation from the unconstrained acceleration
$\mathbf a_0=\mathbf M^{-1}\mathbf b$, without independently
minimizing over the constraint reaction multiplier:
\begin{equation}
G_{\mathrm{Gauss}}(\mathbf a)
=
\frac12(\mathbf a-\mathbf a_0)^T
\mathbf M(\mathbf a-\mathbf a_0).
\end{equation}
Here, the mass matrix defines the physical metric in
acceleration space. Replacing this metric by an arbitrary
positive-definite matrix generally changes the minimizing
constrained acceleration. Thus, the mass metric is
essential to the classical Gauss formulation.

The distinction is between two levels of equivalence.
Lemma A.1 establishes \emph{solution equivalence} for
any positive-definite $\mathbf W$, whereas Lemma A.2
establishes the stronger \emph{functional equivalence}
for the particular choice $\mathbf W=\mathbf M^{-1}$,
under which the reduced residual functional and the
classical Gauss objective differ only by a constant
independent of the admissible acceleration.

For the time-integrated residual action, different
positive-definite weights generally produce different
higher-order stationary equations and potentially
different nonzero-residual stationary branches.
Nevertheless, under the conditions ensuring
$\mathbf R\equiv\mathbf 0$, the recovered physical
dynamics are independent of $\mathbf W$.
Hence, the inverse-mass weighting is not mathematically
necessary for recovering the original equations of motion,
but is physically distinguished by its direct connection
to Gauss' principle and the kinetic-energy metric.

\section{Boundary conditions and stationary branches of the residual action}
\label{app:boundary_conditions}

Sections~4 and 5 distinguish the endpoint conditions that eliminate
variational boundary terms from those that additionally guarantee a
vanishing residual. Here we give the supporting natural-boundary-condition
derivation and two examples illustrating why that distinction matters.

\subsection{Essential and natural boundary conditions}
\label{app:mixed_temporal_conditions}

For the augmented residual action \eqref{eq:residual-action}, write its
integrand as
\begin{equation}
 L^*=\frac12\mathbf R^T\mathbf W\mathbf R
       +\boldsymbol\zeta^T\mathbf g(\mathbf q),
 \qquad \mathbf R=\mathbf M\ddot{\mathbf q}-\mathbf b
                  -\mathbf J^T\boldsymbol\lambda.
 \label{eq:app_residual_action}
\end{equation}
The boundary contribution to the first variation with respect to
$\mathbf q$ is
\begin{equation}
 \left[\left(\frac{\partial L^*}{\partial\dot{\mathbf q}}
   -\frac{d}{dt}\frac{\partial L^*}{\partial\ddot{\mathbf q}}
   \right)^T\boldsymbol\eta
   +\left(\frac{\partial L^*}{\partial\ddot{\mathbf q}}
   \right)^T\dot{\boldsymbol\eta}\right]_{t_1}^{t_2},
 \label{eq:general_boundary_term}
\end{equation}
where $\boldsymbol\eta=\delta\mathbf q$.
Fixing both position and velocity at an endpoint sets
$\boldsymbol\eta=\dot{\boldsymbol\eta}=\mathbf0$ and eliminates
its boundary terms, without restricting $\mathbf R$. In particular,
clamped conditions at both endpoints give
\begin{equation}
 \boldsymbol\eta(t_i)=\dot{\boldsymbol\eta}(t_i)=\mathbf0,
 \qquad i=1,2.
 \label{eq:app_clamped_variations}
\end{equation}

When position is fixed but velocity is free, stationarity instead
requires the natural condition
$\partial L^*/\partial\ddot{\mathbf q}=\mathbf0$.
When both are free, the two natural conditions are
\begin{align}
 \frac{\partial L^*}{\partial\ddot{\mathbf q}}&=\mathbf0,
 \label{eq:app_natural_condition_one}\\
 \frac{\partial L^*}{\partial\dot{\mathbf q}}
 -\frac{d}{dt}\frac{\partial L^*}{\partial\ddot{\mathbf q}}
 &=\mathbf0.
 \label{eq:app_natural_condition_two}
\end{align}
For the residual in \eqref{eq:app_residual_action},
\begin{equation}
 \frac{\partial L^*}{\partial\ddot{\mathbf q}}
 =\mathbf M^T\mathbf W\mathbf R.
 \label{eq:app_acceleration_derivative}
\end{equation}
Since $\mathbf M^T\mathbf W$ is invertible, the first natural
condition implies $\mathbf R=\mathbf0$ at that endpoint.

In particular, prescribe the physical initial state
\begin{equation}
 \mathbf q(t_1)=\mathbf q_0,\qquad
 \dot{\mathbf q}(t_1)=\mathbf v_0,
 \label{eq:app_mixed_initial_data}
\end{equation}
and leave $\mathbf q(t_2)$ and $\dot{\mathbf q}(t_2)$ free.
The initial boundary contribution vanishes by the prescribed state.
At $t_2$, the first natural condition yields
\begin{equation}
 \mathbf R(t_2)=\mathbf0.
 \label{eq:app_terminal_R_zero}
\end{equation}
The second becomes
\begin{equation}
 \left[\frac{\partial L^*}{\partial\dot{\mathbf q}}
 -\frac{d}{dt}(\mathbf M^T\mathbf W\mathbf R)\right]_{t_2}
 =\mathbf0.
 \label{eq:app_second_terminal_condition}
\end{equation}
The first term is proportional to $\mathbf R$, while
\[
 \frac{d}{dt}(\mathbf M^T\mathbf W\mathbf R)
 =\frac{d}{dt}(\mathbf M^T\mathbf W)\mathbf R
   +\mathbf M^T\mathbf W\dot{\mathbf R}.
\]
Using \eqref{eq:app_terminal_R_zero} and invertibility gives
\begin{equation}
 \mathbf R(t_2)=\dot{\mathbf R}(t_2)=\mathbf0.
 \label{eq:app_terminal_cauchy_data}
\end{equation}
Thus the residual conditions prescribed in Theorem~\ref{thm:global-stationarity}
can alternatively arise as natural terminal conditions.
Under the residual uniqueness result of Theorem~\ref{thm:equivalence},
these terminal data force $\mathbf R\equiv\mathbf0$.
The derivation assumes independent free endpoint variations in the
augmented formulation; in a formulation restricted to constraint-tangent
variations, the corresponding natural conditions must be projected
appropriately.

\subsection{Nonphysical stationary trajectories under clamped conditions}

A simple example shows why vanishing boundary terms alone do not
establish equivalence. Consider
\begin{equation}
 S[x]=\frac12\int_0^1R(t)^2\,dt,
 \qquad R=\ddot x.
\end{equation}
Integration by parts gives
\begin{equation}
 \delta S=\int_0^1\ddot R\,\eta\,dt
      +[R\dot\eta-\dot R\eta]_0^1.
\end{equation}
The interior stationarity equation is $\ddot R=x^{(4)}=0$.
With clamped data
\begin{equation}
 x(0)=\dot x(0)=0,\qquad x(1)=1,\qquad\dot x(1)=0,
\end{equation}
all boundary terms vanish, but the stationary trajectory is
\begin{equation}
 x(t)=3t^2-2t^3,\qquad R(t)=6-12t\not\equiv0.
\end{equation}
Indeed, these endpoint data are incompatible with any solution
of the original equation $\ddot x=0$. This illustrates the
additional nonphysical stationary branches admitted by clamped data;
it does not arise from nonuniqueness of the original physical IVP.

\subsection{Residual Uniqueness: Same-Endpoint versus Two-Point Conditions}

The damped pendulum considered in Appendix~\ref{app:pendulum}
provides an illustration of the distinction between
same-endpoint and two-point residual conditions.
The former provide complete Cauchy data for the residual
equation, whereas the latter define a two-point
boundary-value problem whose uniqueness requires
additional analysis.

\paragraph{Physical initial data with natural terminal conditions.}

Consider the damped-pendulum residual
\begin{equation}
    R
    =
    \ddot\theta+\alpha\dot\theta+\kappa\sin\theta,
    \qquad
    \alpha>0,
    \qquad
    \kappa=\frac{g}{\ell}.
    \label{eq:app_pendulum_residual}
\end{equation}
The scalar residual action is
\begin{equation}
    \mathcal S[\theta]
    =
    \frac12\int_{t_1}^{t_2}R^2\,dt.
\end{equation}
Its first variation is
\begin{equation}
    \delta\mathcal S
    =
    \int_{t_1}^{t_2}
    R\left(
        \ddot\eta+\alpha\dot{\eta}
        +\kappa\cos\theta\,\eta
    \right)\,dt.
\end{equation}
After integration by parts,
\begin{align}
    \delta\mathcal S
    &=
    \int_{t_1}^{t_2}
    \left(
        \ddot R-\alpha\dot R
        +\kappa\cos\theta\,R
    \right)\eta\,dt
    \nonumber\\
    &\quad+
    \left[
        R\dot{\eta}+
        \left(\alpha R-\dot R\right)\eta
    \right]_{t_1}^{t_2}.
    \label{eq:app_pendulum_variation}
\end{align}
The interior normal equation is therefore
\begin{equation}
    \ddot R-\alpha\dot R
    +\kappa\cos\theta(t)\,R=0.
    \label{eq:app_pendulum_residual_equation}
\end{equation}

If $\theta(t_1)$ and $\dot\theta(t_1)$ are prescribed
while the terminal state is free, the terminal boundary
terms give
\begin{equation}
    R(t_2)=0,
    \qquad
    \alpha R(t_2)-\dot R(t_2)=0.
\end{equation}
Hence
\begin{equation}
    R(t_2)=0,
    \qquad
    \dot R(t_2)=0.
\end{equation}
For any sufficiently smooth candidate trajectory
$\theta(t)$,
Eq.~\eqref{eq:app_pendulum_residual_equation}
is a homogeneous linear second-order equation in $R$.
Uniqueness of the terminal-value problem therefore gives
$R\equiv0$, and the stationary trajectory satisfies
the original damped-pendulum equation.

This example shows explicitly how natural terminal
conditions can remove the nonzero-residual branches
that may be admitted under clamped two-point
trajectory data.

\paragraph{Residual conditions at opposite endpoints.}

A different temporal formulation imposes
\begin{equation}
    R(t_1)=0,
    \qquad
    R(t_2)=0.
    \label{eq:app_two_point_residual_data}
\end{equation}
These conditions do not provide complete Cauchy data
for the second-order residual equation. Instead, they
define a homogeneous two-point boundary-value problem.
Although $R\equiv0$ is always a solution, it need not
be the unique solution. Residual uniqueness is equivalent
to triviality of the kernel of the corresponding
boundary-value problem.

For the damped pendulum, set $t_1=0$ and $t_2=T$, and make the substitution
\begin{equation}
    R(t)=e^{\alpha t/2}u(t).
\end{equation}
Equation~\eqref{eq:app_pendulum_residual_equation} becomes
\begin{equation}
    \ddot u+\left(\kappa\cos\theta(t)-\frac{\alpha^2}{4}\right)u=0,
    \qquad u(0)=u(T)=0.
\end{equation}
Multiplying by $u$, integrating by parts, and applying the Dirichlet Poincar\'e inequality gives
\begin{equation}
    \frac{\pi^2}{T^2}\int_0^T u^2\,dt
    \leq\int_0^T\dot u^2\,dt
    =\int_0^T\left(\kappa\cos\theta(t)-\frac{\alpha^2}{4}\right)u^2\,dt
    \leq\left(\kappa-\frac{\alpha^2}{4}\right)\int_0^T u^2\,dt.
    \label{eq:app_pendulum_energy_identity}
\end{equation}
If $\alpha<2\sqrt\kappa$, the sufficient condition
\begin{equation}
    T<\frac{\pi}{\sqrt{\kappa-\alpha^2/4}}
    \label{eq:app_short_interval_condition}
\end{equation}
forces $u\equiv0$ and hence $R\equiv0$. If $\alpha\geq2\sqrt\kappa$, the same inequality forces $R\equiv0$ for every finite $T>0$. These conditions are sufficient, not necessary, and apply along any sufficiently regular candidate trajectory with $\cos\theta(t)\leq1$.

The possible failure of uniqueness can be seen more
directly in the small-angle, constant-coefficient
approximation
\begin{equation}
    \ddot R-\alpha\dot R+\kappa R=0.
    \label{eq:app_linearized_residual_equation}
\end{equation}
Writing
\begin{equation}
    R(t)=e^{\alpha t/2}y(t)
\end{equation}
gives
\begin{equation}
    \ddot y+
    \left(
        \kappa-\frac{\alpha^2}{4}
    \right)y=0.
\end{equation}
In the underdamped case, define
\begin{equation}
    \omega_d
    =
    \sqrt{\kappa-\frac{\alpha^2}{4}}.
\end{equation}
The condition $R(0)=0$ gives
\begin{equation}
    R(t)=C e^{\alpha t/2}\sin(\omega_d t),
\end{equation}
and the second endpoint condition becomes
\begin{equation}
    C\sin(\omega_d T)=0.
\end{equation}
Thus, for generic interval lengths,
\begin{equation}
    T\neq\frac{n\pi}{\omega_d},
    \qquad n=1,2,\ldots,
\end{equation}
the only solution is $R\equiv0$. At the exceptional
lengths
\begin{equation}
    T=\frac{n\pi}{\omega_d},
\end{equation}
the residual boundary-value equation admits nonzero
kernel elements of the form
\begin{equation}
    R(t)=C e^{\alpha t/2}\sin(\omega_d t).
\end{equation}
For the critically damped and overdamped
constant-coefficient cases, the transformed residual
equation is nonoscillatory, and zero values at both
endpoints imply $R\equiv0$.

This calculation concerns the linearized residual
boundary-value operator. For the nonlinear pendulum,
the coefficient $\kappa\cos\theta(t)$ depends on the
candidate stationary trajectory, so the exceptional
interval lengths need not take the form derived above.
Likewise, in a general constrained multidimensional
system, conditions imposed on $R$ at opposite endpoints
do not by themselves establish residual uniqueness.
The existence of nonzero kernel elements in the
linearized residual equation does not alone establish
the existence of corresponding solutions of the full
nonlinear coupled system.

\section{Coordinate and Reference-Frame Invariance of the Residual Action}
\label{app:invariance}

The residual variational formulation should represent the same
physical system independently of the generalized coordinates or
reference frame used to describe it. We distinguish invariance
under generalized-coordinate transformations from transformations
between reference frames. The former concerns alternative
coordinate descriptions of the same configuration, while the
latter concerns observers in relative motion.

\subsection{Invariance under generalized-coordinate transformations}

Consider two sets of generalized coordinates $\mathbf q$ and
$\mathbf Q$ describing the same physical configuration, related
by a smooth invertible transformation
\begin{equation}
    \mathbf q=\mathbf q(\mathbf Q),
    \qquad
    \mathbf A=\frac{\partial\mathbf q}{\partial\mathbf Q}.
    \label{eq:appC-coordinate-transformation}
\end{equation}
Here $\mathbf A$ is the transformation Jacobian, assumed
nonsingular.

The generalized velocities satisfy
\begin{equation}
    \dot{\mathbf q}=\mathbf A\dot{\mathbf Q},
\end{equation}
while the accelerations satisfy
\begin{equation}
    \ddot{\mathbf q}
    =
    \mathbf A\ddot{\mathbf Q}
    +\dot{\mathbf A}\dot{\mathbf Q}.
    \label{eq:appC-acceleration-transformation}
\end{equation}

The mass matrix transforms according to
\begin{equation}
    \mathbf M_Q
    =
    \mathbf A^T\mathbf M_q\mathbf A.
    \label{eq:appC-mass-transformation}
\end{equation}
This follows directly from the invariance of kinetic energy,
\begin{equation}
    T
    =
    \frac12\dot{\mathbf q}^T
    \mathbf M_q\dot{\mathbf q}
    =
    \frac12\dot{\mathbf Q}^T
    \mathbf M_Q\dot{\mathbf Q}.
\end{equation}

The residual of the constrained equations of motion is
\begin{equation}
    \mathbf R_q
    =
    \mathbf M_q\ddot{\mathbf q}
    -\mathbf b_q
    -\mathbf J_q^T\boldsymbol\lambda.
\end{equation}
Since the residual represents a generalized force imbalance,
it transforms as a covector:
\begin{equation}
    {
    \mathbf R_Q=\mathbf A^T\mathbf R_q.
    }
    \label{eq:appC-residual-transformation}
\end{equation}
The transformation includes the acceleration-dependent terms
generated by Eq.~\eqref{eq:appC-acceleration-transformation}.
In particular, the constraint Jacobian transforms as
$\mathbf J_Q=\mathbf J_q\mathbf A$. Consistency of the acceleration-affine residual additionally requires
\begin{equation}
\mathbf b_Q=\mathbf A^{\T}\mathbf b_q-\mathbf A^{\T}\mathbf M_q\dot{\mathbf A}\dot{\mathbf Q},
\end{equation}
so that $\mathbf M_Q\ddot{\mathbf Q}-\mathbf b_Q-\mathbf J_Q^{\T}\boldsymbol\lambda=\mathbf A^{\T}\mathbf R_q$.

For the quadratic residual density
\begin{equation}
    L_R=\frac12\mathbf R^T\mathbf W\mathbf R
\end{equation}
to be invariant, the weight matrix must satisfy
\begin{equation}
    {
    \mathbf W_Q
    =
    \mathbf A^{-1}\mathbf W_q\mathbf A^{-T}.
    }
    \label{eq:appC-weight-transformation}
\end{equation}
Indeed,
\begin{align}
    \mathbf R_Q^T\mathbf W_Q\mathbf R_Q
    &=
    \mathbf R_q^T\mathbf A
    \left(
        \mathbf A^{-1}\mathbf W_q\mathbf A^{-T}
    \right)
    \mathbf A^T\mathbf R_q
    \nonumber\\
    &=
    \mathbf R_q^T\mathbf W_q\mathbf R_q.
    \label{eq:appC-density-invariance}
\end{align}
Consequently, the time-integrated residual action is also
invariant under this transformation.

The choice $\mathbf W=\mathbf M^{-1}$ automatically satisfies
Eq.~\eqref{eq:appC-weight-transformation}, since
\begin{equation}
    \mathbf M_Q^{-1}
    =
    \mathbf A^{-1}\mathbf M_q^{-1}\mathbf A^{-T}.
\end{equation}
However, this is not the only admissible choice.
Any smooth symmetric positive-definite weight that transforms
according to Eq.~\eqref{eq:appC-weight-transformation}
defines a coordinate-invariant residual action.
For example,
\begin{equation}
    \mathbf W=\mathbf M^{-1}\mathbf C\mathbf M^{-1},
\end{equation}
where $\mathbf C$ is any positive-definite covariant
tensor, also satisfies this requirement.

Thus, coordinate invariance does not uniquely determine
$\mathbf W=\mathbf M^{-1}$. The inverse-mass weighting
is distinguished by its direct connection to the
kinetic-energy metric and classical Gauss' principle,
as discussed in Appendix~\ref{app:gauss-p}.

\paragraph{Example: Cartesian and polar coordinates.}

Consider a particle of mass $m$ moving in a plane.
Let its Cartesian and polar coordinates be
\begin{equation}
    \mathbf q=
    \begin{pmatrix}x\\y\end{pmatrix},
    \qquad
    \mathbf Q=
    \begin{pmatrix}r\\\theta\end{pmatrix},
\end{equation}
with
\begin{equation}
    x=r\cos\theta,
    \qquad
    y=r\sin\theta.
\end{equation}
The transformation Jacobian is
\begin{equation}
    \mathbf A=
    \begin{pmatrix}
        \cos\theta & -r\sin\theta\\
        \sin\theta & r\cos\theta
    \end{pmatrix},
    \qquad r>0.
    \label{eq:appC-polar-jacobian}
\end{equation}

In Cartesian coordinates,
\begin{equation}
    \mathbf M_{\mathrm{cart}}=m\mathbf I,
    \qquad
    \mathbf W_{\mathrm{cart}}=\frac1m\mathbf I.
\end{equation}
Using Eq.~\eqref{eq:appC-mass-transformation},
the polar mass matrix is
\begin{equation}
    \mathbf M_{\mathrm{polar}}
    =
    m\begin{pmatrix}
        1&0\\
        0&r^2
    \end{pmatrix},
\end{equation}
and its inverse is
\begin{equation}
    \mathbf W_{\mathrm{polar}}
    =
    \frac1m
    \begin{pmatrix}
        1&0\\
        0&r^{-2}
    \end{pmatrix}.
    \label{eq:appC-polar-weight}
\end{equation}

Let the applied Cartesian force be
$\mathbf F=(F_x,F_y)^T$. The Cartesian residual is
\begin{equation}
    \mathbf R_{\mathrm{cart}}
    =
    \begin{pmatrix}
        m\ddot x-F_x\\
        m\ddot y-F_y
    \end{pmatrix}.
    \label{eq:appC-cartesian-residual}
\end{equation}
Define the physical radial and tangential force components
\begin{equation}
\begin{aligned}
    F_r&=F_x\cos\theta+F_y\sin\theta,\\
    F_\theta&=-F_x\sin\theta+F_y\cos\theta.
\end{aligned}
\end{equation}
Using the Cartesian-to-polar acceleration transformation,
the generalized residual becomes
\begin{equation}
    \mathbf R_{\mathrm{polar}}
    =
    \begin{pmatrix}
        m(\ddot r-r\dot\theta^2)-F_r\\
        mr^2\ddot\theta+2mr\dot r\dot\theta-rF_\theta
    \end{pmatrix}.
    \label{eq:appC-polar-residual}
\end{equation}
Direct substitution verifies that
\begin{equation}
    \mathbf R_{\mathrm{polar}}
    =
    \mathbf A^T\mathbf R_{\mathrm{cart}}.
\end{equation}

The Cartesian quadratic residual is
\begin{equation}
    \mathbf R_{\mathrm{cart}}^T
    \mathbf W_{\mathrm{cart}}
    \mathbf R_{\mathrm{cart}}
    =
    \frac1m\left(R_x^2+R_y^2\right).
\end{equation}
In polar coordinates, the corresponding expression is
\begin{equation}
    \mathbf R_{\mathrm{polar}}^T
    \mathbf W_{\mathrm{polar}}
    \mathbf R_{\mathrm{polar}}
    =
    \frac1m\left(
        R_r^2+\frac{R_\theta^2}{r^2}
    \right).
\end{equation}
Since the generalized angular residual is $r$ times
the tangential force imbalance, these expressions
are identical:
\begin{equation}
    {
    \mathbf R_{\mathrm{cart}}^T
    \mathbf W_{\mathrm{cart}}
    \mathbf R_{\mathrm{cart}}
    =
    \mathbf R_{\mathrm{polar}}^T
    \mathbf W_{\mathrm{polar}}
    \mathbf R_{\mathrm{polar}}.
    }
    \label{eq:appC-cart-polar-invariance}
\end{equation}

This example demonstrates that the metric components
generally differ between coordinate systems even though
the residual action represents the same scalar quantity.
Choosing $\mathbf W=\mathbf I$ independently in Cartesian
and polar coordinates would not, in general, preserve
this invariance.

\subsection{Invariance under changes of reference frame}

A change of reference frame differs from a change of
generalized coordinates because the observers may be
in relative motion. We distinguish inertial and
non-inertial reference frames.

\paragraph{Galilean transformations between inertial frames.}

Consider two inertial Cartesian frames related by
\begin{equation}
    \mathbf x'
    =
    \mathbf O^T(\mathbf x-\mathbf x_0-\mathbf Vt),
    \label{eq:appC-galilean-transformation}
\end{equation}
where $\mathbf O$ is a constant orthogonal matrix
and $\mathbf V$ is a constant relative velocity.
Differentiation gives
\begin{equation}
    \ddot{\mathbf x}'
    =
    \mathbf O^T\ddot{\mathbf x}.
\end{equation}
The applied force transforms as
$\mathbf F'=\mathbf O^T\mathbf F$, assuming the
underlying force law is Galilean covariant.
Consequently, for a particle of mass $m$,
\begin{equation}
\begin{aligned}
    \mathbf R'
    &=m\ddot{\mathbf x}'-\mathbf F'\\
    &=\mathbf O^T(m\ddot{\mathbf x}-\mathbf F)\\
    &=\mathbf O^T\mathbf R.
\end{aligned}
\end{equation}
With the correspondingly transformed weight
$\mathbf W'=\mathbf O^T\mathbf W\mathbf O$,
\begin{equation}
    \mathbf R'^T\mathbf W'\mathbf R'
    =
    \mathbf R^T\mathbf W\mathbf R.
\end{equation}
Thus, the residual action is invariant under
Galilean changes of inertial reference frame.

\paragraph{Accelerating and rotating reference frames.}

For a general time-dependent rigid change of frame,
write
\begin{equation}
    \mathbf x
    =
    \mathbf b(t)+\mathbf O(t)\mathbf y,
    \qquad
    \mathbf O^T\mathbf O=\mathbf I,
    \label{eq:appC-moving-frame}
\end{equation}
where $\mathbf b(t)$ is the moving-frame origin
and $\mathbf O(t)$ its orientation.

Define the skew-symmetric angular-velocity matrix
\begin{equation}
    \boldsymbol\Omega
    =
    \mathbf O^T\dot{\mathbf O}.
\end{equation}
The acceleration transformation is
\begin{equation}
\begin{aligned}
    \mathbf O^T\ddot{\mathbf x}
    ={}&
    \ddot{\mathbf y}
    +2\boldsymbol\Omega\dot{\mathbf y}\\
    &+
    \left(
        \dot{\boldsymbol\Omega}
        +\boldsymbol\Omega^2
    \right)\mathbf y
    +\mathbf O^T\ddot{\mathbf b}.
\end{aligned}
\label{eq:appC-moving-acceleration}
\end{equation}

Newton's equation in the moving frame consequently
takes the form
\begin{equation}
    m\ddot{\mathbf y}
    =
    \mathbf F_{\mathrm{eff}},
\end{equation}
where
\begin{equation}
\begin{aligned}
    \mathbf F_{\mathrm{eff}}
    ={}&
    \mathbf O^T\mathbf F
    -m\mathbf O^T\ddot{\mathbf b}\\
    &-2m\boldsymbol\Omega\dot{\mathbf y}\\
    &-m\left(
        \dot{\boldsymbol\Omega}
        +\boldsymbol\Omega^2
    \right)\mathbf y.
\end{aligned}
\label{eq:appC-effective-force}
\end{equation}
The additional terms represent translational,
Coriolis, Euler, and centrifugal inertial forces.

Defining the moving-frame residual by
\begin{equation}
    \mathbf R_{\mathrm{moving}}
    =
    m\ddot{\mathbf y}-\mathbf F_{\mathrm{eff}},
\end{equation}
Eqs.~\eqref{eq:appC-moving-acceleration} and
\eqref{eq:appC-effective-force} give
\begin{equation}
    {
    \mathbf R_{\mathrm{moving}}
    =
    \mathbf O^T\mathbf R_{\mathrm{inertial}}.
    }
\end{equation}
The quadratic residual density is therefore
invariant when the weight is transformed consistently.

Hence, the residual formulation inherits the usual
reference-frame transformation properties of Newtonian
mechanics. In non-inertial frames, invariance requires
including the appropriate inertial forces; the equations
are not invariant if these terms are omitted. The moving-frame calculation establishes covariance of the residual and action when the transformed force law is used; if an ideal scleronomic constraint becomes time dependent in the moving frame, this calculation alone does not extend the stationary-equation equivalence theorem to that rheonomic formulation.

In summary, generalized-coordinate invariance requires
the weight matrix to transform as a contravariant
metric, whereas reference-frame consistency requires
the force-balance residual to include all forces
appropriate to the observer. Under these conditions,
the residual action is invariant, and its stationary
trajectories transform consistently. The inverse-mass
choice $\mathbf W=\mathbf M^{-1}$ provides a natural
realization of these requirements, without being
the unique admissible weighting.

\section{Rigid-Rod Pendulum with Linear Drag}
\label{app:pendulum}

We now illustrate the abstract residual formulation of Sections~2 and 3 on a concrete mechanical system. The derivation of a pendulum's equations of motion is frequently used to introduce the application of Lagrangian mechanics to a familiar system \citep{thornton_classical_2008}, \citep{taylor_classical_2005}.
The goal is to explicitly connect the general $\boldsymbol{q}$-based formulation to the polar coordinate representation $(r,\theta)$ and to make transparent how the mass matrix, residual, and quadratic weighting arise in this example. In particular, we apply our general variational principle to a rigid-rod (length-constrained) pendulum in two-dimensional polar coordinates experiencing linear drag-- a constrained dissipative physical system.  

For the planar pendulum we take
\begin{equation}
    \boldsymbol{q}(t) = \begin{pmatrix} r(t) \\ \theta(t) \end{pmatrix}.
\end{equation}
The rigid-rod (length $\ell$) condition is imposed with the holonomic constraint
\begin{equation}
g(\boldsymbol{q}) = r - \ell = 0.
\label{eq:pend_constraint}
\end{equation}
Hence
\begin{equation}
   \textbf{J}(\boldsymbol{q}) = \nabla g(\boldsymbol{q}) = \begin{pmatrix} 1 & 0 \end{pmatrix}.
\end{equation}
To determine the mass matrix associated with the generalized coordinates
$\boldsymbol{q}=(r,\theta)^{\top}$, we first express the Cartesian position of the pendulum mass as
\begin{equation}
    \textbf{x}(\boldsymbol{q})=
    \begin{pmatrix}r\sin\theta\\-r\cos\theta\end{pmatrix},
\end{equation}
where $\theta$ is measured from the downward vertical and the Cartesian vertical coordinate is positive upwards. Differentiating with respect to time yields
\begin{equation}
    \dot{\textbf{x}}=\textbf{A}(\boldsymbol{q})\dot{\boldsymbol{q}},
    \qquad
    \textbf{A}(\boldsymbol{q})=
    \frac{\partial\textbf{x}}{\partial\boldsymbol{q}}
    =\begin{pmatrix}
        \sin\theta&r\cos\theta\\
        -\cos\theta&r\sin\theta
    \end{pmatrix},
    \label{eq:pendulum_coordinate_jacobian}
\end{equation}
where $\textbf{A}$ is the Jacobian of the coordinate transformation, distinct from the constraint Jacobian $\textbf{J}=\begin{pmatrix}1&0\end{pmatrix}$ associated with $r-\ell=0$. The kinetic energy of the pendulum can therefore be written as
\begin{equation}
\begin{aligned}
    T&=\frac12m\dot{\textbf{x}}^{\top}\dot{\textbf{x}}
     =\frac12\dot{\boldsymbol{q}}^{\top}(m\textbf{A}^{\top}\textbf{A})\dot{\boldsymbol{q}}\ =\frac12m(\dot r^2+r^2\dot\theta^2).
\end{aligned}
\label{eq:pendulum_kinetic_energy}
\end{equation}
Identifying the mass matrix as the matrix in the representation $T=\frac12\dot{\boldsymbol{q}}^{\top}\textbf{M}\dot{\boldsymbol{q}}$ gives
\begin{equation}
    \textbf{M}(\boldsymbol{q})=m\textbf{A}^{\top}\textbf{A}
    =\begin{pmatrix}m&0\\0&mr^2\end{pmatrix}.
    \label{eq:pendulum_mass_matrix}
\end{equation}
Thus, the mass matrix represents the kinetic energy metric in generalized coordinates and is symmetric positive definite for $m>0$ and $r>0$. Although the rigid rod imposes $r=\ell$, we retain both generalized coordinates and the configuration dependence of $\textbf{M}$ in order to incorporate the constraint explicitly in the variational formulation. In the following subsection, we show that the same matrix arises as the coefficient matrix of the generalized accelerations in the governing equations.

\subsection{Governing equations and residual construction}
\label{sec:pendulum_governing_equations}

We now derive the governing equations of the constrained pendulum. The gravitational potential energy is $V=-mgr\cos\theta$, so the classical Lagrangian is
\begin{equation}
    L=T-V=\frac12m\left(\dot r^2+r^2\dot\theta^2\right)
    +mgr\cos\theta.
\end{equation}
We assume a linear drag force in Cartesian coordinates of the form
$\textbf{f}_d=-\eta\dot{\textbf{x}}$, where $\eta\geq 0$ is the drag coefficient. Since $\delta\textbf{x}=\textbf{A}\delta\boldsymbol{q}$, the principle of virtual work gives the corresponding generalized force as
\begin{equation}
    \textbf{Q}_d=\textbf{A}^{\top}\textbf{f}_d
    =-\eta\textbf{A}^{\top}\textbf{A}\dot{\boldsymbol{q}}
    =-\eta\begin{pmatrix}\dot r\\ r^2\dot\theta\end{pmatrix}.
\end{equation}
The constraint force is represented by $\textbf{J}^{\top}\lambda$, where $\lambda$ is the signed radial reaction force associated with the constraint $r-\ell=0$. The forced Euler--Lagrange equations are thus
\begin{equation}
    \frac{d}{dt}\frac{\partial L}{\partial\dot{\boldsymbol{q}}}
    -\frac{\partial L}{\partial\boldsymbol{q}}
    =\textbf{Q}_d+\textbf{J}^{\top}\lambda.
\end{equation}
Expanding in the radial and angular coordinates yields
\begin{equation}
\begin{aligned}
    m\ddot r-mr\dot\theta^2-mg\cos\theta
        &=-\eta\dot r+\lambda,\\
    mr^2\ddot\theta+2mr\dot r\dot\theta+mgr\sin\theta
        &=-\eta r^2\dot\theta.
\end{aligned}
\label{eq:pendulum_lower_order}
\end{equation}
These equations may be expressed in the form
\begin{equation}
    \textbf{M}(\boldsymbol{q})\ddot{\boldsymbol{q}}
    =\textbf{F}(\boldsymbol{q},\dot{\boldsymbol{q}})
    +\textbf{J}^{\top}\lambda,
\end{equation}
where
\begin{equation}
    \textbf{F}=\begin{pmatrix}
        mr\dot\theta^2+mg\cos\theta-\eta\dot r\\
        -2mr\dot r\dot\theta-mgr\sin\theta-\eta r^2\dot\theta
    \end{pmatrix}.
\end{equation}
The coefficient matrix of the generalized accelerations is precisely the mass matrix obtained from the kinetic energy.

The same equations can be obtained directly from Newton's second law. Let $\textbf{f}_g$, $\textbf{f}_d$, and $\textbf{f}_c$ denote the gravitational, drag, and constraint forces, respectively, in Cartesian coordinates. Projecting Newton's second law onto the generalized coordinate directions gives
\begin{equation}
\begin{aligned}
    m\textbf{A}^{\top}\ddot{\textbf{x}}
    &=\textbf{A}^{\top}(\textbf{f}_g+\textbf{f}_d+\textbf{f}_c),\\
    \textbf{M}\ddot{\boldsymbol{q}}
    +m\textbf{A}^{\top}\dot{\textbf{A}}\dot{\boldsymbol{q}}
    &=\textbf{A}^{\top}(\textbf{f}_g+\textbf{f}_d+\textbf{f}_c),
\end{aligned}
\end{equation}
where the second equality follows from differentiating $\dot{\textbf{x}}=\textbf{A}\dot{\boldsymbol{q}}$. In particular,
\begin{equation}
    m\textbf{A}^{\top}\dot{\textbf{A}}\dot{\boldsymbol{q}}
    =\begin{pmatrix}-mr\dot\theta^2\\2mr\dot r\dot\theta\end{pmatrix},
    \qquad
    \textbf{A}^{\top}\textbf{f}_g
    =\begin{pmatrix}mg\cos\theta\\-mgr\sin\theta\end{pmatrix}.
\end{equation}
Together with $\textbf{A}^{\top}\textbf{f}_c=\textbf{J}^{\top}\lambda$, these expressions recover \eqref{eq:pendulum_lower_order}. 

We define the residual vector as stated in section 2 as
\begin{equation}
    \textbf{R}=\textbf{M}\ddot{\boldsymbol{q}}-\textbf{F}
    -\textbf{J}^{\top}\lambda
    =\begin{pmatrix}R_r\\R_\theta\end{pmatrix},
\end{equation}
where
\begin{equation}
\begin{aligned}
    R_r&=m\ddot r-mr\dot\theta^2-mg\cos\theta+\eta\dot r-\lambda,\\
    R_\theta&=mr^2\ddot\theta+2mr\dot r\dot\theta
        +mgr\sin\theta+\eta r^2\dot\theta.
\end{aligned}
\label{eq:pendulum_generalized_residuals}
\end{equation}
The physical equations of motion correspond to $\textbf{R}=\textbf{0}$ together with the geometric constraint $r-\ell=0$.

\subsection{Stationarity of the Residual Action}

For the pendulum, the weight matrix is 
\begin{equation}
    \textbf{W}(\boldsymbol{q})=\textbf{M}^{-1}(\boldsymbol{q})
    =\begin{pmatrix}m^{-1}&0\\0&(mr^2)^{-1}\end{pmatrix}.
\end{equation}
We define the residual action with respect to the augmented Lagrangian $L^*$
\begin{align}
L^*&=\frac{R_r^2}{2m}+\frac{R_\theta^2}{2mr^2}
    +\zeta(r-\ell) , &\ 
    \mathcal{S}
=
\int_{t_1}^{t_2} L^\ast dt. 
\end{align}
with admissible endpoint variations. We take variations with respect to the scalar multipliers $\zeta$ and $\lambda$. 
\begin{align}
    \frac{\partial L^\ast}{\partial \zeta}
= r - \ell = 0, &\ \qquad \frac{\partial L^\ast}{\partial\lambda}
=
-\frac{1}{m}R_r
\end{align}
Stationarity implies $R_r = 0$. In order to find the last normal equation \ref{eq:normal-system} as stated in \ref{thm:global-stationarity}, we find the variation with respect to the angular variable $\theta$. 
The stationarity condition is the following (also generally known as the higher-order Euler-Lagrange equation):
\begin{equation}
    \frac{\partial L^\ast}{\partial\theta}
    -\frac{d}{dt}\left(
        \frac{\partial L^\ast}{\partial\dot\theta}
    \right)
    +\frac{d^2}{dt^2}\left(
        \frac{\partial L^\ast}{\partial\ddot\theta}
    \right)=0.
\end{equation}
After imposing $r=\ell$, $\dot r=\ddot r=0$, and $R_r=0$, the angular residual is
\begin{equation}
    R_\theta
    =
    m\ell^2\ddot\theta+\eta \ell^2\dot\theta+mg\ell\sin\theta,
\end{equation}
and its derivatives are
\begin{align}
    \frac{\partial L_\theta^\ast}{\partial\theta}
    &=\frac{g}{\ell}\cos\theta\, R_\theta,
     && \frac{\partial L_\theta^\ast}{\partial\dot\theta}
    =\frac{\eta}{m}R_\theta, &&
    \frac{\partial L_\theta^\ast}{\partial\ddot\theta}
    =R_\theta.
\end{align}
Therefore, the angular normal equation is
\begin{equation}
    \ddot R_\theta
    -\frac{\eta}{m}\dot R_\theta
    +\frac{g}{\ell}\cos\theta\,R_\theta=0.
    \label{eq:pendulum-angular-normal}
\end{equation}

Equation~\eqref{eq:pendulum-angular-normal} is fourth order in $\theta$. The zero-residual condition $R_\theta=0$ satisfies it identically and gives
\begin{equation}
    \ddot\theta+\frac{\eta}{m}\dot\theta
    +\frac{g}{\ell}\sin\theta=0.
    \label{eq: normalized-angular-residual}
\end{equation}
Thus, the physical damped-pendulum trajectory forms a stationary branch of the integrated residual action. Equation
\eqref{eq:pendulum-angular-normal} may also admit solutions with
$R_\theta\neq0$ in the absence of sufficient residual endpoint conditions, so global stationarity alone does not recover the
physical equation. On the branch $R_r = R_\theta = 0$, the remaining $r$-variation reduces to $\zeta = 0$; hence $(r, \theta, \lambda, \zeta)$ satisfies all stationary equations. 

With the terminal residual conditions $R_\theta(t_2)=0$ and
$\dot R_\theta(t_2)=0$, uniqueness of the homogeneous residual equation
\eqref{eq:pendulum-angular-normal} implies $R_\theta(t)\equiv0$ throughout
$[t_1,t_2]$. Together with $R_r=0$ and prescribed initial angular position
and velocity, the global stationary formulation therefore recovers the
physical damped-pendulum initial-value problem, as established generally
in Theorem~\ref{thm:equivalence}.

\subsection{Instantaneous minimization}

At fixed $(r,\theta,\dot r,\dot\theta)$ we minimize the following function, given the rigid-rod requirements: 
\begin{equation}
    \Psi(\textbf{a},\lambda)=\frac{R_r^2}{2m}
       +\frac{R_\theta^2}{2mr^2},
    \qquad \textbf{a}=(\ddot r, \ddot \theta)^\top.
\end{equation}
\[
r=\ell,\qquad \dot r=0,\qquad \ddot r=0.
\]
The instantaneous minimization conditions of Theorem \ref{thm:instantaneous-minimum} may be expressed in terms of the remaining independent variables $a_\theta$ and $\lambda$ as
\begin{equation}
    \frac{\partial\Psi}{\partial a_\theta}=R_\theta \implies R_\theta = 0,
    \qquad
    \frac{\partial\Psi}{\partial\lambda}=-\frac{R_r}{m} \implies R_r = 0.
\end{equation}
The condition $R_r=0$ determines the radial constraint reaction, while $R_\theta=0$ gives
\begin{equation}
    \ddot\theta+\frac{\eta}{m}\dot\theta
    +\frac{g}{\ell}\sin\theta=0.
\end{equation}
Thus, pointwise residual minimization recovers the physical constrained pendulum equations. These zero-residual equations define a stationary branch of the integrated residual action, but global stationarity does not require every stationary trajectory to lie on this branch.

Furthermore, the Hessian with respect to $(\lambda,\ddot\theta)$ is
\begin{equation}
    \nabla^2\Psi=
    \begin{pmatrix}
        1/m & 0\\
        0 & m\ell^2
    \end{pmatrix}\succ0,
\end{equation}
so this stationary point is the unique pointwise minimizer.
Hence these conditions determine the unique instantaneous minimizer, given by
\begin{equation}
\begin{aligned}
    \ddot \theta^*&=-\frac{\eta}{m}\dot\theta-\frac{g}{\ell}\sin\theta,\\
    \lambda^*&=-m\ell\dot\theta^2-mg\cos\theta.
\end{aligned}
\label{eq:pendulum_instantaneous_solution}
\end{equation}

\subsection{Comparison of the pointwise and global formulations}

For the integrated residual action, variation with respect to
$\lambda$ gives $R_r=0$, while variation with respect to $\theta$
produces the fourth-order normal equation
\[
\ddot R_\theta-\frac{\eta}{m}\dot R_\theta
+\frac{g}{\ell}\cos\theta\,R_\theta=0.
\]
The physical condition $R_\theta=0$ satisfies this equation and
therefore defines a stationary branch of the global formulation.
However, in the absence of sufficient residual endpoint conditions, the normal equation may also admit solutions with
$R_\theta\neq0$. For the pointwise residual problem, strict convexity implies that the
unique minimizer satisfies
\[
R_r=R_\theta=0,
\]
and therefore recovers the classical constrained pendulum equations. Thus the lower-order physical dynamics embed into the
higher-order stationary system, but the two systems do not generally
have identical solution spaces.

The angular normal equation illustrates the higher-order
stationary dynamics associated with the residual action,
while the physical pendulum equation corresponds to its
zero-residual branch. As established in
Corollary~\ref{cor:physical-ivp}, appropriate natural
terminal conditions eliminate nonzero-residual stationary
branches and recover the physical initial-value problem.
Appendix~\ref{app:boundary_conditions}, Section B.3,
examines this residual uniqueness property explicitly
for the damped pendulum.

\end{document}